\documentclass[aps,prl,reprint,floatfix,raggedbottom,superscriptaddress,longbibliography]{revtex4-1}
\usepackage{amsmath,amssymb,graphicx}
\usepackage[colorlinks=true,linkcolor=blue,citecolor=blue,urlcolor=blue,bookmarksnumbered=true]{hyperref}
\usepackage{txfonts}
\usepackage[british]{babel}
\begin{document}

\title{Competing Pathways for Electric-Field-Driven Chirality Switching in NbOCl$_2$ \\
at Finite Temperature}

\author{Zhengyu Tu}
\affiliation{College of Materials Science and Engineering, Hunan University, Changsha 410082, China }
\affiliation{Shenyang National Laboratory for Materials Science, Institute of Metal Research, Chinese Academy of Sciences, Shenyang 110016, China}

\author{Jiantao Wang}
\affiliation{Shenyang National Laboratory for Materials Science, Institute of Metal Research, Chinese Academy of Sciences, Shenyang 110016, China}

\author{Hao Wang}
\affiliation{Shenyang National Laboratory for Materials Science, Institute of Metal Research, Chinese Academy of Sciences, Shenyang 110016, China}
\affiliation{School of Materials Science and Engineering, University of Science and Technology of China, Shenyang 110016, China}

\author{Pengfei Guan}
\affiliation{Ningbo Institute of Materials Technology and Engineering, Chinese Academy of Sciences, Ningbo, Zhejiang 315201, China}

\author{Yan Sun}
\affiliation{Shenyang National Laboratory for Materials Science, Institute of Metal Research, Chinese Academy of Sciences, Shenyang 110016, China}
\affiliation{School of Materials Science and Engineering, University of Science and Technology of China, Shenyang 110016, China}

\author{Xing-Qiu Chen}
\email{xingqiu.chen@imr.ac.cn}
\affiliation{Shenyang National Laboratory for Materials Science, Institute of Metal Research, Chinese Academy of Sciences, Shenyang 110016, China}
\affiliation{School of Materials Science and Engineering, University of Science and Technology of China, Shenyang 110016, China}

\author{Peitao Liu}
\email{ptliu@imr.ac.cn}
\affiliation{Shenyang National Laboratory for Materials Science, Institute of Metal Research, Chinese Academy of Sciences, Shenyang 110016, China}
\affiliation{School of Materials Science and Engineering, University of Science and Technology of China, Shenyang 110016, China}

\begin{abstract}
Controlling structural handedness in chiral crystals is a fundamental challenge.
Although an electric field can favor one enantiomer,
how this preference leads to collective chirality switching at finite temperature remains unclear.
Here, we investigate this process in NbOCl$_2$ by combining machine-learning molecular dynamics
with nudged elastic band and finite-field first-principles calculations.
We identify an energetically favored chain-by-chain pathway
in which a reversed segment nucleates and grows along an individual Nb--O chain.
Reversal then preferentially spreads to a neighboring chain, allowing the reversed region to expand without creating extra domain boundaries.
An applied electric field lowers the barriers for both steps, while thermal fluctuations facilitate reversal.
At the same fraction of reversed chains, the spatial organization can still vary from extended domains to dispersed regions.
Finally, field-driven switching between the two enantiomers reversibly changes the sign of the zero-bias shift current,
suggesting a route to electrical writing and optical readout of structural handedness.
\end{abstract}

\maketitle

\emph{Introduction}---A chiral crystal cannot be superimposed on its mirror image~\cite{Crassous_2023_NRM, Bousquet_2025_JPCM}.
Changing its handedness can alter its optical response~\cite{Sun_2020_PRB,Hayashida_2021_JACS},
while coupling chirality to polar order offers a route to electrical control~\cite{Behera_2022_SAdv, Han_2026_NatCommun,Fava_2024_PRB}.
In the absence of symmetry-breaking perturbations, the two enantiomers are energetically degenerate.
A central challenge is therefore to lift this degeneracy in a controlled manner.
External perturbations can lift this degeneracy~\cite{Oiwa_2022_PRL,Zeiger_2026_AdvFunctMater},
induce chirality in achiral crystals~\cite{Romao_2024_ACSNano, Zeng_2025_Science,Ren_2025_AdvFunctMater,Zeng_2026_Nature},
or favor one handedness~\cite{Fava_2025_PRL,Song_2026_PRL}.
How does this thermodynamic preference translate into collective switching?
In an extended crystal, reversal can begin locally~\cite{Luo_2026_PRB}, as in ferroelectric domain switching~\cite{Shin_2007_Nature,Liu_2016_Nature}.
Once a small region reverses, what determines whether it grows or a new region nucleates elsewhere?

Layered niobium oxide dihalides NbOX$_2$ ($X$ = Cl, Br, I) are particularly suited to addressing this question
because their structural handedness is closely coupled to electric polarization~\cite{Fang_2021_AdvMater,GutierrezAmigo_2026_PRL}.
These materials also exhibit ferroelectric order~\cite{Jia_2019_NanoscaleHoriz,Liu_2023_ACSNano,Chen_2021_APL}
and tunable nonlinear optical responses~\cite{Ye_2023_NatCommun,Abdelwahab_2022_NatPhoton,Guo_2023_Nature,Fu_2024_AdvFunctMater,Zhang_2024_PRB}.
In NbOCl$_2$, local electric fields can induce one-dimensional ferroelectric strips~\cite{Liu_2023_ACSNano},
pointing to the importance of spatial anisotropy in polarization reversal.
First-principles calculations have further identified two mirror-related $\mathrm{C}2$ structures with opposite polarizations
and shown that an electric field can favor one handedness over the other~\cite{GutierrezAmigo_2026_PRL}.
Photoinduced structural transformations~\cite{Dansou_2025_PRMater}
and photostriction-assisted enantiomer selection have also been proposed,
together with opposite shift-current responses for the two enantiomers~\cite{CardenasGamboa_2026_NPQM}.
Competing polar and antipolar orders further enrich the structural landscape of NbOCl$_2$.
Machine-learning molecular dynamics (MD) simulations predict field-induced antiferroelectric-to-ferroelectric switching in shear-strained monolayers~\cite{Mao_2026_CPL},
while experiments reveal coexisting polar and antipolar domains and reversible strain-driven switching between them~\cite{Hou_2026_PRL}.

Despite these advances, how chirality reversal spreads through an extended NbOCl$_2$ crystal at finite temperature remains unclear.
An electric field modifies the relative energies of structural configurations and the barriers between them, while thermal fluctuations enable barrier crossing.
Resolving this competition in bulk NbOCl$_2$ requires tracking individual Nb--O bond rearrangements while allowing domains to form and spread across many unit cells.

Here, we combine machine-learning-accelerated MD simulations of 96,000 atoms with nudged elastic band (NEB) calculations
and finite-field density functional theory (DFT).
We uncover a chain-by-chain reversal mechanism.
A reversed segment nucleates and grows along one Nb--O chain, after which the energetic cost of creating additional boundaries favors reversal of a neighboring chain.
Thermal fluctuations can also facilitate competing sequences, giving rise to distinct spatial patterns at comparable degrees of reversal.
Finally, we show how the zero-bias shift current tracks a complete electric-field switching cycle.

\begin{figure}[!tp]
\centering
\includegraphics[width=0.8\columnwidth]{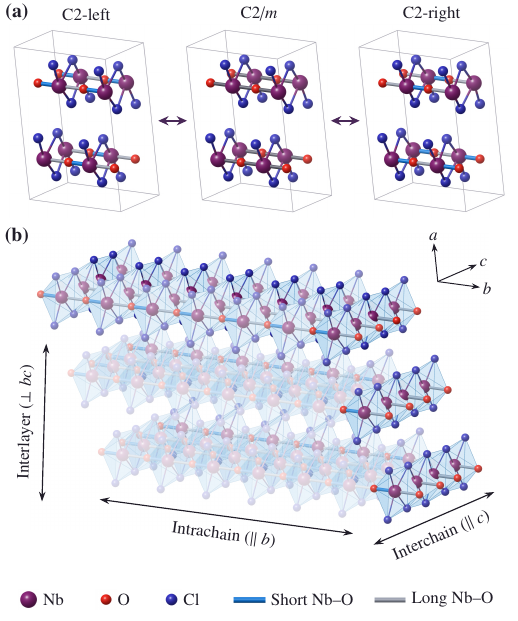}
\caption{Structural chirality and chain geometry of NbOCl$_2$.
(a) Chirality reversal between the two $\mathrm{C}2$ enantiomers reverses the Nb off-centering along $b$,
interchanging the short (blue) and long (gray) Nb--O bonds.
The two bonds are equal in length in the achiral $\mathrm{C}2/m$ structure.
(b) Layered crystal structure of NbOCl$_2$.
Within each layer, parallel Nb--O chains extend along $b$ and are arranged side by side along $c$.}
\label{fig:1}
\end{figure}

\emph{Results}---Within each NbOCl$_2$ layer, parallel Nb--O chains extend along $b$ and are arranged
side by side along $c$~\cite{Jia_2019_NanoscaleHoriz,GutierrezAmigo_2026_PRL} [Fig.~\ref{fig:1}(b)].
Reflection perpendicular to $b$ interchanges the two $\mathrm{C}2$ enantiomers and
leaves the achiral $\mathrm{C}2/m$ structure invariant [Fig.~\ref{fig:1}(a) and Supplemental Table~\ref*{sm:structures}~\cite{SM}].
To track the interchange of the long and short Nb--O bonds, we define a local order parameter at each Nb site $i$:
\begin{equation}
s_{i}(t) = \frac{d_{i,L}(t) - d_{i,S}(t)}{d_{i,L}^{\text{ref}} - d_{i,S}^{\text{ref}}},\label{eq:local-order}
\end{equation}
where $L$ and $S$ label the O neighbors forming the long and short bonds in the reference $\mathrm{C}2$ enantiomer.
We track these same neighbors throughout the simulation.
The sign of $s_i$ tracks the direction of Nb off-centering along $b$ and thus distinguishes the local bond orientations associated with the two enantiomers.
The reference and ideally reversed configurations have $s_i=+1$ and $-1$, respectively, while equal bond lengths give $s_i=0$.

\begin{figure*}[!tp]
\centering
\includegraphics[width=0.85\textwidth]{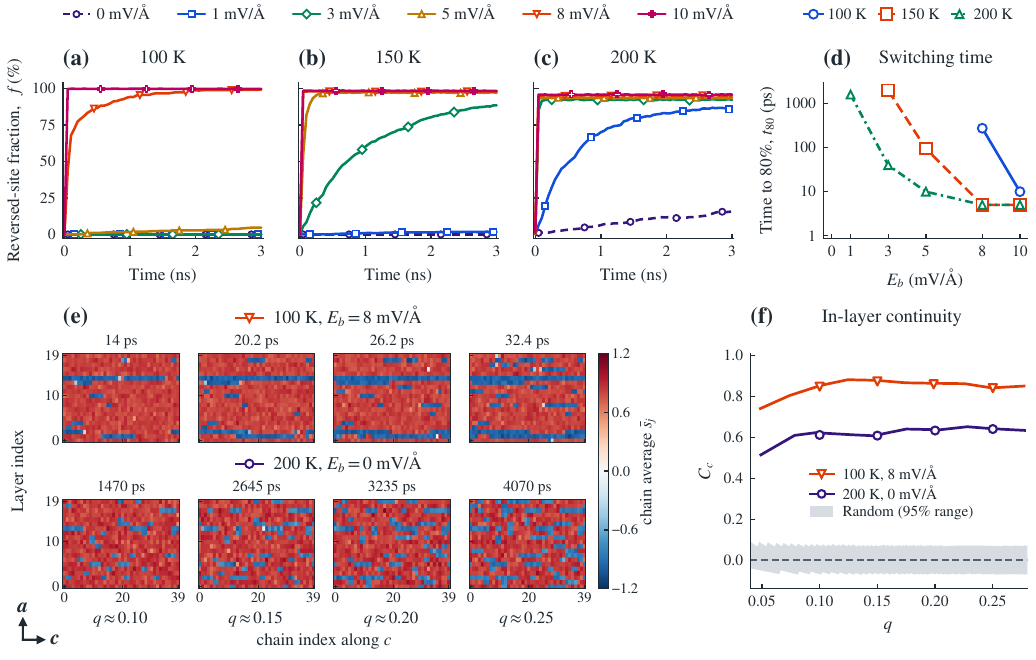}
\caption{Reversal kinetics and spatial correlations in NbOCl$_2$.
(a)--(c) Fraction $f(t)$ of reversed Nb sites ($s_i<-0.5$) at the indicated temperatures and fields.
(d) First sampled time at which $f\geq0.8$ within 3~ns.
(e) Chain-averaged order parameters $\bar{s}_j$ at approximately matched reversed-chain fractions $q$
for 100~K at 8~mV/\AA{} (top) and 200~K in zero field (bottom, extended to 5~ns).
Each pixel represents one chain. Rows index layers and columns index chains along $c$.
(f) In-layer continuity $C_c$.
Symbols denote the snapshots in (e), and solid lines connect bin averages.
The dashed line and shading indicate the mean and central 95\% range for random placement at fixed $q$.}
\label{fig:2}
\end{figure*}

To investigate structural reversal under the combined influence of electric fields and thermal fluctuations,
we performed MD simulations using a moment tensor potential (MTP)~\cite{Shapeev_2016_MMS,PhysRevLett.134.178001,PhysRevMaterials.9.053805}
interfaced with LAMMPS~\cite{Thompson_2022_CPC,Novikov_2021}.
The MTP was benchmarked against DFT energies, forces, stresses, energy--volume curves, and phonon dispersions (Supplemental Figs.~\ref*{sm:parity}--\ref*{sm:phonons}).
The periodic cell contained 96,000 atoms in 20 layers, each with 40 chains of 30 Nb sites.
Starting from the same $\mathrm{C}2$ enantiomer, we ran one trajectory per temperature--field pair at 100, 150, and 200~K with $E_b$ ranging from 0 to 10~mV/\AA{}.
We coupled the field to fixed Born effective charges [Supplemental Eqs.~(\ref*{sm:enthalpy}) and~(\ref*{sm:force})].
For homogeneous reversal, the fixed-charge model reproduces the total dipole change
between the two enantiomers to within 3.4\% of the Berry-phase result [Supplemental Fig.~\ref*{sm:dipole}(a)].
We define $f(t)$ as the fraction of Nb sites with $s_i(t)<-0.5$ [Supplemental Eq.~(\ref*{sm:fraction})].

Figures~\ref{fig:2}(a)--(c) show that both increasing field and temperature generally accelerate reversal.
To quantify this dependence, we define $t_{80}$ as the first time at which $f(t)\geq 0.8$.
At 150~K, increasing $E_b$ from 3 to 5~mV/\AA{} reduces $t_{80}$ from 1995 to 95~ps.
Similarly, at a fixed field of 3~mV/\AA{}, increasing the temperature from 150 to 200~K reduces $t_{80}$ from 1995 to 40~ps.
Within the 3-ns observation window, the lowest sampled fields at which 80\% reversal occurs are 8, 3, and 1~mV/\AA{} at 100, 150, and 200~K, respectively [Fig.~\ref{fig:2}(d)].
This decrease is consistent with thermally assisted barrier crossing.
Even at zero field, 15.8\% of the Nb sites satisfy the local reversal criterion after 3~ns at 200~K [Fig.~\ref{fig:2}(c)].

To characterize the spatial organization of reversal,
we define $q$ as the fraction of chains with $\bar{s}_j=\frac{1}{30}\sum_{i\in j}s_i<0$ [Supplemental Eq.~(\ref*{sm:chains})].
At $q=0.15$, both snapshots in Fig.~\ref{fig:2}(e) contain 120 reversed chains.
Yet the largest contiguous region spans 40 chains at 100~K under 8~mV/\AA{} and only eight chains at 200~K in zero field.
Counting boundaries between oppositely oriented neighboring chains along $c$ across all layers,
including periodic boundaries, gives the total number of boundaries $B_c=26$ and 80, respectively.
We define the in-layer continuity as
\begin{equation}
    C_c=1-\frac{B_c}{\langle B_c\rangle_{\mathrm{rand}}},
\end{equation}
where $\langle B_c\rangle_{\mathrm{rand}}$ is the expected boundary count for random placement of the same number of reversed chains [Supplemental Eq.~(\ref*{sm:random-mean})].
A larger $C_c$ indicates a stronger tendency for reversed chains to form contiguous regions.
At comparable $q$, both trajectories exhibit substantially greater continuity than expected at random,
with consistently higher $C_c$ at 100~K under 8~mV/\AA{} than at 200~K in zero field [Fig.~\ref{fig:2}(f) and Supplemental Fig.~\ref*{sm:random-maps}].
What favors the growth of an existing reversed region over the formation of a new one?

\begin{figure*}[!t]
\centering
\includegraphics[width=0.85\textwidth]{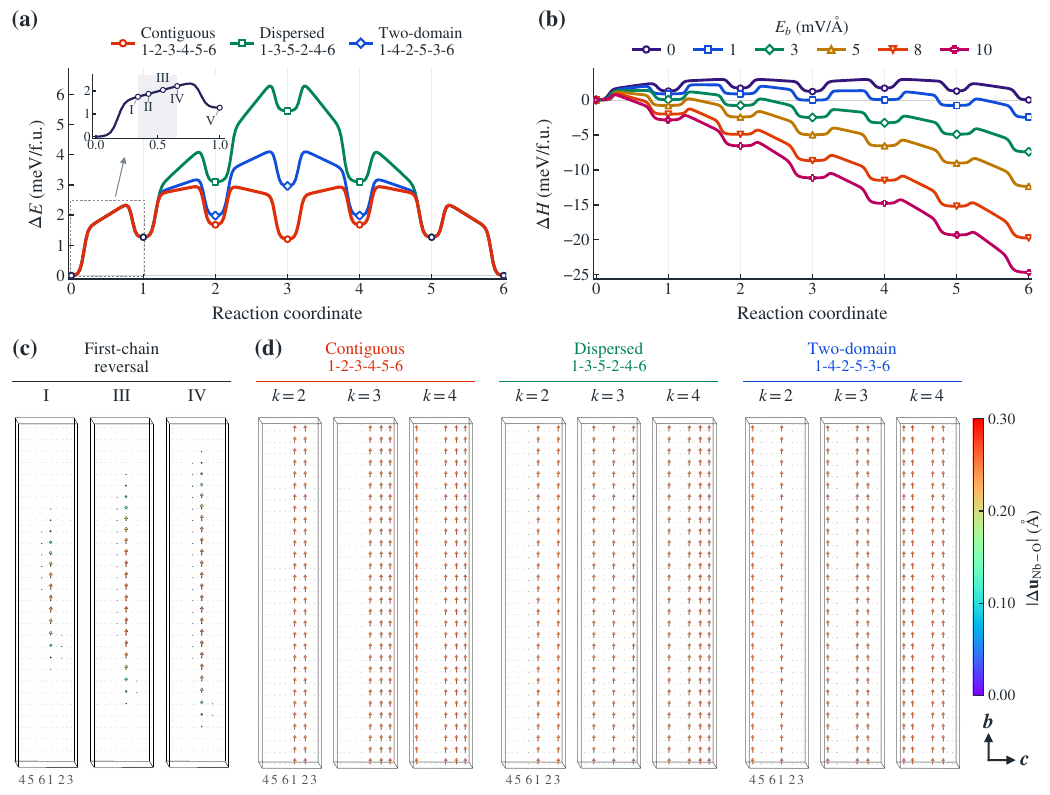}
\caption{Reversal pathways in a periodic monolayer of six chains (180 formula units).
(a) Zero-field energy profiles for three prescribed reversal sequences. The inset resolves reversal of the first chain.
(b) Electric enthalpy along the contiguous-growth pathway relative to the initial state at each field.
Energies are given per formula unit.
Each unit interval in (a) and (b) corresponds to one chain reversal.
(c) Growth of a reversed segment in configurations I, III, and IV.
(d) Arrangements with $k=2$, 3, and 4 reversed chains under periodic boundary conditions.
Chains are displayed in the order $4,5,6,1,2,3$.
Arrows show changes in Nb off-centering relative to the initial configuration, and color indicates their magnitude.}
\label{fig:3}
\end{figure*}

To address this question, we performed climbing-image NEB calculations with improved tangents~\cite{Henkelman_2000_CI, Henkelman_2000_JCP} using the MTP.
The MTP reproduces the main features of DFT energy profiles for shorter chains [Supplemental Fig.~\ref*{sm:paths}].
Using a periodic monolayer containing six chains of 30 Nb sites each [Supplemental Fig.~\ref*{sm:size}],
we compared three prescribed reversal sequences connecting the same enantiomers.
After a common initial chain reversal, the pathways proceed through contiguous growth,
dispersed reversal, or two-domain growth [Fig.~\ref{fig:3}(a) and (d) and Supplemental Fig.~\ref*{sm:sequences}].

We first study how reversal proceeds within a single Nb--O chain.
We find that the mechanism of intrachain reversal depends on the chain length.
Short chains reverse nearly in unison, whereas longer chains support the nucleation and growth of a locally reversed segment [Supplemental Fig.~\ref*{sm:size}(c)].
For the 30-site chain, this growth gives rise to a gently rising, nearly linear segment of the energy profile between configurations I and IV [inset of Fig.~\ref{fig:3}(a)].
The reversed segment expands along $b$, encompassing 8, 16, and 20 Nb sites in configurations I, III, and IV, respectively [Fig.~\ref{fig:3}(c)],
before spanning the entire chain in configuration V.
The MD trajectories directly resolve this process.
At 100~K under 8~mV/\AA{}, a reversed segment grows in both directions from five to all 30 Nb sites ($s_i<0$) within 0.6~ps [Supplemental Fig.~\ref*{sm:cold}(b)].
A similar event occurs at 200~K in zero field [Supplemental Fig.~\ref*{sm:hot}(b)].

Once the first chain has reversed, which chain has the lowest forward barrier for reversal?
With chain 1 reversed, the forward barriers for reversing chains 2, 4, and 3 are 1.69, 1.91, and 2.82~meV/f.u., respectively.
Thus, reversal of the adjacent chain 2 has the lowest barrier.
The maximum energies relative to the common initial state are 2.96, 4.12, and 6.28~meV/f.u. for contiguous growth,
two-domain growth, and dispersed reversal, respectively [Fig.~\ref{fig:3}(a) and Supplemental Table~\ref*{sm:seq}].
The origin of this preference becomes clearer when we compare configurations with the same number $k$ of reversed chains [Fig.~\ref{fig:3}(d)].
For $k=3$, the contiguous, two-domain, and alternating arrangements contain two, four, and six boundaries between
oppositely oriented chains, respectively, under periodic boundary conditions.
Their energies increase in the same order [Fig.~\ref{fig:3}(a)], consistent with an energetic cost of creating additional boundaries.
At $k=2$, the two noncontiguous arrangements have the same number of boundaries but different energies, indicating that their spatial arrangement also matters.
Together, these results explain the energetic preference for extending an existing reversed region.

We next investigate how an electric field modifies the energetics of the contiguous-growth pathway.
We independently optimized the contiguous-growth pathway at each field using the electric enthalpy and forces defined in Supplemental Eqs.~(\ref*{sm:enthalpy}) and~(\ref*{sm:force}).
Increasing $E_b$ from 0 to 8~mV/\AA{} lowers the forward barriers for reversing the first and
adjacent chains from 2.34 to 0.87 and from 1.69 to 0.75~meV/f.u., respectively [Fig.~\ref{fig:3}(b)].
The field thus facilitates both intrachain reversal and interchain propagation.
The preference for adjacent-chain reversal favors contiguous growth, while thermal fluctuations may facilitate competing sequences,
consistent with the spatial patterns in Figs.~\ref{fig:2}(e) and (f).

\begin{figure*}[!t]
\centering
\includegraphics[width=0.85\textwidth]{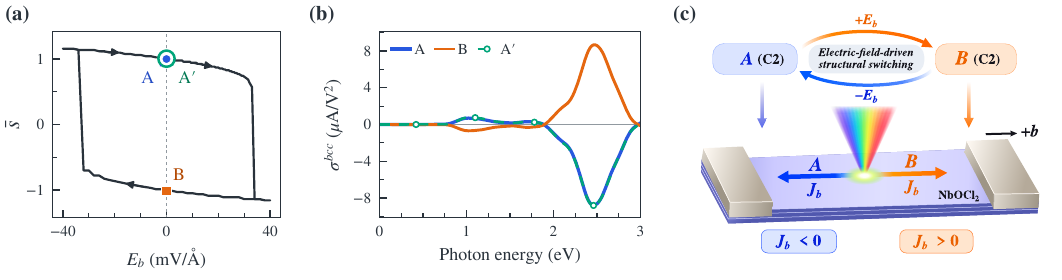}
\caption{Reversible electric-field-induced chirality switching and its optical signature in NbOCl$_2$.
(a) Mean structural order parameter $\overline{s}$ versus applied field $E_b$ along $b$; arrows indicate the sweep direction.
A (filled circle) is the initial zero-field state; B (square) and $\mathrm{A}'$ (open circle) are the zero-field states obtained after positive- and negative-field cycling, respectively.
(b) Calculated bulk shift-current conductivity $\sigma^{bcc}$ of the three zero-field states for light polarized along $c$ and current projected along $b$.
(c) Proposed two-terminal device for electrical writing and zero-bias optical readout.
The arrows labeled A and B indicate the photocurrent directions for the two alternative written states under identical $c$-polarized illumination.
}
\label{fig:4}
\end{figure*}

To study whether the two enantiomers can be reversibly selected by an electric field,
we relaxed the ionic positions at each step of a quasistatic field cycle
using self-consistent finite-field DFT~\cite{Souza_2002_PRL,PhysRevLett.89.157602,LIU2027115271} in a fixed 16-atom cell.
The mean order parameter $\bar{s}$ [Supplemental Eq.~(\ref*{sm:cycle})] tracks the cycle $0\to+40\to-40\to0$~mV/\AA{} [Fig.~\ref{fig:4}(a)].
Applying and removing the positive field switches the crystal from A to its mirror-related state B.
The subsequent negative-field sweep restores the original orientation in A$'$.
The field cycle thus connects the two enantiomeric states reversibly, with each orientation persisting after structural relaxation at zero field.
Note that these homogeneous switching fields are not directly comparable to those from finite-temperature MD, where local reversal and propagation are accessible.

After the electric field is removed, can the switched handedness be identified?
Previous calculations predicted opposite shift currents for mirror-related enantiomers in NbOX$_2$~\cite{CardenasGamboa_2026_NPQM}.
Here, we examine how this response evolves over a complete switching cycle.
We calculated the bulk shift-current spectra of the three zero-field states using Wannier interpolation~\cite{Sipe_2000_PRB,Young_2012_PRL, Mostofi_2014_CPC,IbanezAzpiroz_2018_PRB}.
Reflection across the $ac$ plane reverses the current along $b$ while preserving the optical electric field along $c$ [Supplemental Eq.~(\ref*{sm:shift})].
Accordingly, at the sampled photon energies from 1.96 to 2.86~eV, $\sigma^{bcc}$ changes from negative in A to positive in B and back to negative in A$'$ [Fig.~\ref{fig:4}(b)].
The spectra of A and A$'$ nearly coincide. Together with reported photodetection in NbOCl$_2$~\cite{Huang_2024_SmallSci}, these results suggest a two-terminal device [Fig.~\ref{fig:4}(c)].
Voltage pulses of opposite polarity would select the two enantiomers, and the photocurrent direction under identical $c$-polarized illumination would identify the written state at zero bias.

\emph{Conclusion}---Our results explain how a uniform electric field can drive chirality reversal in NbOCl$_2$ one chain at a time.
A reversed segment first grows along an individual Nb--O chain.
The energetic cost of creating additional boundaries then favors growth across neighboring chains.
Competing reversal sequences can nevertheless produce markedly different spatial patterns at the same reversed-chain fraction.
The shift current retains a signature of the selected handedness after field removal.
The shared chain geometry of NbOBr$_2$ and NbOI$_2$ offers a direct test of this mechanism.
If it operates in these materials, domain imaging should reveal reversed regions first lengthening along a chain and then widening across neighboring chains.

\emph{Acknowledgments}---This work was supported by the
National Natural Science Foundation of China (52422112, 52671026, and 52188101)
and the Science and Technology Major Project of Liaoning Province (2024JH1/11700032).

\bibliography{Reference}

\begin{thebibliography}{55}%
\makeatletter
\providecommand \@ifxundefined [1]{%
 \@ifx{#1\undefined}
}%
\providecommand \@ifnum [1]{%
 \ifnum #1\expandafter \@firstoftwo
 \else \expandafter \@secondoftwo
 \fi
}%
\providecommand \@ifx [1]{%
 \ifx #1\expandafter \@firstoftwo
 \else \expandafter \@secondoftwo
 \fi
}%
\providecommand \natexlab [1]{#1}%
\providecommand \enquote  [1]{``#1''}%
\providecommand \bibnamefont  [1]{#1}%
\providecommand \bibfnamefont [1]{#1}%
\providecommand \citenamefont [1]{#1}%
\providecommand \href@noop [0]{\@secondoftwo}%
\providecommand \href [0]{\begingroup \@sanitize@url \@href}%
\providecommand \@href[1]{\@@startlink{#1}\@@href}%
\providecommand \@@href[1]{\endgroup#1\@@endlink}%
\providecommand \@sanitize@url [0]{\catcode `\\12\catcode `\$12\catcode
  `\&12\catcode `\#12\catcode `\^12\catcode `\_12\catcode `\%12\relax}%
\providecommand \@@startlink[1]{}%
\providecommand \@@endlink[0]{}%
\providecommand \url  [0]{\begingroup\@sanitize@url \@url }%
\providecommand \@url [1]{\endgroup\@href {#1}{\urlprefix }}%
\providecommand \urlprefix  [0]{URL }%
\providecommand \Eprint [0]{\href }%
\providecommand \doibase [0]{http://dx.doi.org/}%
\providecommand \selectlanguage [0]{\@gobble}%
\providecommand \bibinfo  [0]{\@secondoftwo}%
\providecommand \bibfield  [0]{\@secondoftwo}%
\providecommand \translation [1]{[#1]}%
\providecommand \BibitemOpen [0]{}%
\providecommand \bibitemStop [0]{}%
\providecommand \bibitemNoStop [0]{.\EOS\space}%
\providecommand \EOS [0]{\spacefactor3000\relax}%
\providecommand \BibitemShut  [1]{\csname bibitem#1\endcsname}%
\let\auto@bib@innerbib\@empty
\bibitem [{\citenamefont {Crassous}\ \emph {et~al.}(2023)\citenamefont
  {Crassous}, \citenamefont {Fuchter}, \citenamefont {Freedman}, \citenamefont
  {Kotov}, \citenamefont {Moon}, \citenamefont {Beard},\ and\ \citenamefont
  {Feldmann}}]{Crassous_2023_NRM}%
  \BibitemOpen
  \bibfield  {author} {\bibinfo {author} {\bibfnamefont {J.}~\bibnamefont
  {Crassous}}, \bibinfo {author} {\bibfnamefont {M.~J.}\ \bibnamefont
  {Fuchter}}, \bibinfo {author} {\bibfnamefont {D.~E.}\ \bibnamefont
  {Freedman}}, \bibinfo {author} {\bibfnamefont {N.~A.}\ \bibnamefont {Kotov}},
  \bibinfo {author} {\bibfnamefont {J.}~\bibnamefont {Moon}}, \bibinfo {author}
  {\bibfnamefont {M.~C.}\ \bibnamefont {Beard}}, \ and\ \bibinfo {author}
  {\bibfnamefont {S.}~\bibnamefont {Feldmann}},\ }\bibfield  {title} {\enquote
  {\bibinfo {title} {Materials for chiral light control},}\ }\href {\doibase
  10.1038/s41578-023-00543-3} {\bibfield  {journal} {\bibinfo  {journal} {Nat.
  Rev. Mater.}\ }\textbf {\bibinfo {volume} {8}},\ \bibinfo {pages} {365}
  (\bibinfo {year} {2023})}\BibitemShut {NoStop}%
\bibitem [{\citenamefont {Bousquet}\ \emph {et~al.}(2025)\citenamefont
  {Bousquet}, \citenamefont {Fava}, \citenamefont {Romestan}, \citenamefont
  {G{\'o}mez-Ortiz}, \citenamefont {McCabe},\ and\ \citenamefont
  {Romero}}]{Bousquet_2025_JPCM}%
  \BibitemOpen
  \bibfield  {author} {\bibinfo {author} {\bibfnamefont {E.}~\bibnamefont
  {Bousquet}}, \bibinfo {author} {\bibfnamefont {M.}~\bibnamefont {Fava}},
  \bibinfo {author} {\bibfnamefont {Z.}~\bibnamefont {Romestan}}, \bibinfo
  {author} {\bibfnamefont {F.}~\bibnamefont {G{\'o}mez-Ortiz}}, \bibinfo
  {author} {\bibfnamefont {E.~E.}\ \bibnamefont {McCabe}}, \ and\ \bibinfo
  {author} {\bibfnamefont {A.~H.}\ \bibnamefont {Romero}},\ }\bibfield  {title}
  {\enquote {\bibinfo {title} {Structural chirality and related properties in
  periodic inorganic solids: Review and perspectives},}\ }\href {\doibase
  10.1088/1361-648X/adb674} {\bibfield  {journal} {\bibinfo  {journal} {J.
  Phys.: Condens. Matter}\ }\textbf {\bibinfo {volume} {37}},\ \bibinfo {pages}
  {163004} (\bibinfo {year} {2025})}\BibitemShut {NoStop}%
\bibitem [{\citenamefont {Sun}\ \emph {et~al.}(2020)\citenamefont {Sun},
  \citenamefont {Xu}, \citenamefont {Zhang}, \citenamefont {Le},\ and\
  \citenamefont {Felser}}]{Sun_2020_PRB}%
  \BibitemOpen
  \bibfield  {author} {\bibinfo {author} {\bibfnamefont {Y.}~\bibnamefont
  {Sun}}, \bibinfo {author} {\bibfnamefont {Q.}~\bibnamefont {Xu}}, \bibinfo
  {author} {\bibfnamefont {Y.}~\bibnamefont {Zhang}}, \bibinfo {author}
  {\bibfnamefont {C.}~\bibnamefont {Le}}, \ and\ \bibinfo {author}
  {\bibfnamefont {C.}~\bibnamefont {Felser}},\ }\bibfield  {title} {\enquote
  {\bibinfo {title} {Optical method to detect the relationship between
  chirality of reciprocal space chiral multifold fermions and real space chiral
  crystals},}\ }\href {\doibase 10.1103/PhysRevB.102.104111} {\bibfield
  {journal} {\bibinfo  {journal} {Phys. Rev. B}\ }\textbf {\bibinfo {volume}
  {102}},\ \bibinfo {pages} {104111} (\bibinfo {year} {2020})}\BibitemShut
  {NoStop}%
\bibitem [{\citenamefont {Hayashida}\ \emph {et~al.}(2021)\citenamefont
  {Hayashida}, \citenamefont {Kimura}, \citenamefont {Urushihara},
  \citenamefont {Asaka},\ and\ \citenamefont {Kimura}}]{Hayashida_2021_JACS}%
  \BibitemOpen
  \bibfield  {author} {\bibinfo {author} {\bibfnamefont {T.}~\bibnamefont
  {Hayashida}}, \bibinfo {author} {\bibfnamefont {K.}~\bibnamefont {Kimura}},
  \bibinfo {author} {\bibfnamefont {D.}~\bibnamefont {Urushihara}}, \bibinfo
  {author} {\bibfnamefont {T.}~\bibnamefont {Asaka}}, \ and\ \bibinfo {author}
  {\bibfnamefont {T.}~\bibnamefont {Kimura}},\ }\bibfield  {title} {\enquote
  {\bibinfo {title} {Observation of ferrochiral transition induced by an
  antiferroaxial ordering of antipolar structural units in
  {Ba(TiO)Cu$_4$(PO$_4$)$_4$}},}\ }\href {\doibase 10.1021/jacs.1c00391}
  {\bibfield  {journal} {\bibinfo  {journal} {J. Am. Chem. Soc.}\ }\textbf
  {\bibinfo {volume} {143}},\ \bibinfo {pages} {3638} (\bibinfo {year}
  {2021})}\BibitemShut {NoStop}%
\bibitem [{\citenamefont {Behera}\ \emph {et~al.}(2022)\citenamefont {Behera}
  \emph {et~al.}}]{Behera_2022_SAdv}%
  \BibitemOpen
  \bibfield  {author} {\bibinfo {author} {\bibfnamefont {P.}~\bibnamefont
  {Behera}} \emph {et~al.},\ }\bibfield  {title} {\enquote {\bibinfo {title}
  {Electric field control of chirality},}\ }\href {\doibase
  10.1126/sciadv.abj8030} {\bibfield  {journal} {\bibinfo  {journal} {Sci.
  Adv.}\ }\textbf {\bibinfo {volume} {8}},\ \bibinfo {pages} {eabj8030}
  (\bibinfo {year} {2022})}\BibitemShut {NoStop}%
\bibitem [{\citenamefont {Han}\ \emph {et~al.}(2026)\citenamefont {Han} \emph
  {et~al.}}]{Han_2026_NatCommun}%
  \BibitemOpen
  \bibfield  {author} {\bibinfo {author} {\bibfnamefont {X.-B.}\ \bibnamefont
  {Han}} \emph {et~al.},\ }\bibfield  {title} {\enquote {\bibinfo {title}
  {Coupled ferroelectricity and phonon chirality},}\ }\href {\doibase
  10.1038/s41467-026-73317-4} {\bibfield  {journal} {\bibinfo  {journal} {Nat.
  Commun.}\ }\textbf {\bibinfo {volume} {17}},\ \bibinfo {pages} {7836}
  (\bibinfo {year} {2026})}\BibitemShut {NoStop}%
\bibitem [{\citenamefont {Fava}\ \emph {et~al.}(2024)\citenamefont {Fava},
  \citenamefont {Lafargue-Dit-Hauret}, \citenamefont {Romero},\ and\
  \citenamefont {Bousquet}}]{Fava_2024_PRB}%
  \BibitemOpen
  \bibfield  {author} {\bibinfo {author} {\bibfnamefont {M.}~\bibnamefont
  {Fava}}, \bibinfo {author} {\bibfnamefont {W.}~\bibnamefont
  {Lafargue-Dit-Hauret}}, \bibinfo {author} {\bibfnamefont {A.~H.}\
  \bibnamefont {Romero}}, \ and\ \bibinfo {author} {\bibfnamefont
  {E.}~\bibnamefont {Bousquet}},\ }\bibfield  {title} {\enquote {\bibinfo
  {title} {Ferroelectricity and chirality in the {Pb$_5$Ge$_3$O$_{11}$}
  crystal},}\ }\href {\doibase 10.1103/PhysRevB.109.024113} {\bibfield
  {journal} {\bibinfo  {journal} {Phys. Rev. B}\ }\textbf {\bibinfo {volume}
  {109}},\ \bibinfo {pages} {024113} (\bibinfo {year} {2024})}\BibitemShut
  {NoStop}%
\bibitem [{\citenamefont {Oiwa}\ and\ \citenamefont
  {Kusunose}(2022)}]{Oiwa_2022_PRL}%
  \BibitemOpen
  \bibfield  {author} {\bibinfo {author} {\bibfnamefont {R.}~\bibnamefont
  {Oiwa}}\ and\ \bibinfo {author} {\bibfnamefont {H.}~\bibnamefont
  {Kusunose}},\ }\bibfield  {title} {\enquote {\bibinfo {title} {Rotation,
  electric-field responses, and absolute enantioselection in chiral
  crystals},}\ }\href {\doibase 10.1103/PhysRevLett.129.116401} {\bibfield
  {journal} {\bibinfo  {journal} {Phys. Rev. Lett.}\ }\textbf {\bibinfo
  {volume} {129}},\ \bibinfo {pages} {116401} (\bibinfo {year}
  {2022})}\BibitemShut {NoStop}%
\bibitem [{\citenamefont {Zeiger}\ \emph {et~al.}(2026)\citenamefont {Zeiger},
  \citenamefont {Dragland}, \citenamefont {Sj{\"o}kvist}, \citenamefont
  {Beanland}, \citenamefont {Meier}, \citenamefont {Grande}, \citenamefont
  {Senn},\ and\ \citenamefont {Grendal}}]{Zeiger_2026_AdvFunctMater}%
  \BibitemOpen
  \bibfield  {author} {\bibinfo {author} {\bibfnamefont {C.~R.}\ \bibnamefont
  {Zeiger}}, \bibinfo {author} {\bibfnamefont {R.~S.}\ \bibnamefont
  {Dragland}}, \bibinfo {author} {\bibfnamefont {R.}~\bibnamefont
  {Sj{\"o}kvist}}, \bibinfo {author} {\bibfnamefont {R.}~\bibnamefont
  {Beanland}}, \bibinfo {author} {\bibfnamefont {D.}~\bibnamefont {Meier}},
  \bibinfo {author} {\bibfnamefont {T.}~\bibnamefont {Grande}}, \bibinfo
  {author} {\bibfnamefont {M.~S.}\ \bibnamefont {Senn}}, \ and\ \bibinfo
  {author} {\bibfnamefont {O.~G.}\ \bibnamefont {Grendal}},\ }\bibfield
  {title} {\enquote {\bibinfo {title} {Chiral lone-pair helices with handedness
  coupling to electric-strain fields},}\ }\href {\doibase
  10.1002/adfm.202520641} {\bibfield  {journal} {\bibinfo  {journal} {Adv.
  Funct. Mater.}\ }\textbf {\bibinfo {volume} {36}},\ \bibinfo {pages} {e20641}
  (\bibinfo {year} {2026})}\BibitemShut {NoStop}%
\bibitem [{\citenamefont {Romao}\ and\ \citenamefont
  {Juraschek}(2024)}]{Romao_2024_ACSNano}%
  \BibitemOpen
  \bibfield  {author} {\bibinfo {author} {\bibfnamefont {C.~P.}\ \bibnamefont
  {Romao}}\ and\ \bibinfo {author} {\bibfnamefont {D.~M.}\ \bibnamefont
  {Juraschek}},\ }\bibfield  {title} {\enquote {\bibinfo {title}
  {Phonon-induced geometric chirality},}\ }\href {\doibase
  10.1021/acsnano.4c05978} {\bibfield  {journal} {\bibinfo  {journal} {ACS
  Nano}\ }\textbf {\bibinfo {volume} {18}},\ \bibinfo {pages} {29550} (\bibinfo
  {year} {2024})}\BibitemShut {NoStop}%
\bibitem [{\citenamefont {Zeng}\ \emph {et~al.}(2025)\citenamefont {Zeng},
  \citenamefont {F\"{o}rst}, \citenamefont {Fechner}, \citenamefont {Buzzi},
  \citenamefont {Amuah}, \citenamefont {Putzke}, \citenamefont {Moll},
  \citenamefont {Prabhakaran}, \citenamefont {Radaelli},\ and\ \citenamefont
  {Cavalleri}}]{Zeng_2025_Science}%
  \BibitemOpen
  \bibfield  {author} {\bibinfo {author} {\bibfnamefont {Z.}~\bibnamefont
  {Zeng}}, \bibinfo {author} {\bibfnamefont {M.}~\bibnamefont {F\"{o}rst}},
  \bibinfo {author} {\bibfnamefont {M.}~\bibnamefont {Fechner}}, \bibinfo
  {author} {\bibfnamefont {M.}~\bibnamefont {Buzzi}}, \bibinfo {author}
  {\bibfnamefont {E.~B.}\ \bibnamefont {Amuah}}, \bibinfo {author}
  {\bibfnamefont {C.}~\bibnamefont {Putzke}}, \bibinfo {author} {\bibfnamefont
  {P.~J.~W.}\ \bibnamefont {Moll}}, \bibinfo {author} {\bibfnamefont
  {D.}~\bibnamefont {Prabhakaran}}, \bibinfo {author} {\bibfnamefont {P.~G.}\
  \bibnamefont {Radaelli}}, \ and\ \bibinfo {author} {\bibfnamefont
  {A.}~\bibnamefont {Cavalleri}},\ }\bibfield  {title} {\enquote {\bibinfo
  {title} {Photo-induced chirality in a nonchiral crystal},}\ }\href {\doibase
  10.1126/science.adr4713} {\bibfield  {journal} {\bibinfo  {journal}
  {Science}\ }\textbf {\bibinfo {volume} {387}},\ \bibinfo {pages} {431}
  (\bibinfo {year} {2025})}\BibitemShut {NoStop}%
\bibitem [{\citenamefont {Ren}\ \emph {et~al.}(2025)\citenamefont {Ren},
  \citenamefont {Jung}, \citenamefont {Chen}, \citenamefont {Wang},
  \citenamefont {Zhao}, \citenamefont {Vasudevan}, \citenamefont {Hachtel},
  \citenamefont {Lupini}, \citenamefont {Chi}, \citenamefont {Xiao},
  \citenamefont {Ravichandran},\ and\ \citenamefont
  {Mishra}}]{Ren_2025_AdvFunctMater}%
  \BibitemOpen
  \bibfield  {author} {\bibinfo {author} {\bibfnamefont {G.}~\bibnamefont
  {Ren}}, \bibinfo {author} {\bibfnamefont {G.~Y.}\ \bibnamefont {Jung}},
  \bibinfo {author} {\bibfnamefont {H.}~\bibnamefont {Chen}}, \bibinfo {author}
  {\bibfnamefont {C.}~\bibnamefont {Wang}}, \bibinfo {author} {\bibfnamefont
  {B.}~\bibnamefont {Zhao}}, \bibinfo {author} {\bibfnamefont {R.~K.}\
  \bibnamefont {Vasudevan}}, \bibinfo {author} {\bibfnamefont {J.~A.}\
  \bibnamefont {Hachtel}}, \bibinfo {author} {\bibfnamefont {A.~R.}\
  \bibnamefont {Lupini}}, \bibinfo {author} {\bibfnamefont {M.}~\bibnamefont
  {Chi}}, \bibinfo {author} {\bibfnamefont {D.}~\bibnamefont {Xiao}}, \bibinfo
  {author} {\bibfnamefont {J.}~\bibnamefont {Ravichandran}}, \ and\ \bibinfo
  {author} {\bibfnamefont {R.}~\bibnamefont {Mishra}},\ }\bibfield  {title}
  {\enquote {\bibinfo {title} {Strain-driven stabilization of a
  room-temperature chiral multiferroic with coupled ferroaxial and
  ferroelectric order},}\ }\href {\doibase 10.1002/adfm.202416560} {\bibfield
  {journal} {\bibinfo  {journal} {Adv. Funct. Mater.}\ }\textbf {\bibinfo
  {volume} {35}},\ \bibinfo {pages} {2416560} (\bibinfo {year}
  {2025})}\BibitemShut {NoStop}%
\bibitem [{\citenamefont {Zeng}\ \emph {et~al.}(2026)\citenamefont {Zeng},
  \citenamefont {F{\"o}rst}, \citenamefont {Fechner}, \citenamefont {Deng},
  \citenamefont {Cavalleri},\ and\ \citenamefont
  {Radaelli}}]{Zeng_2026_Nature}%
  \BibitemOpen
  \bibfield  {author} {\bibinfo {author} {\bibfnamefont {Z.}~\bibnamefont
  {Zeng}}, \bibinfo {author} {\bibfnamefont {M.}~\bibnamefont {F{\"o}rst}},
  \bibinfo {author} {\bibfnamefont {M.}~\bibnamefont {Fechner}}, \bibinfo
  {author} {\bibfnamefont {X.}~\bibnamefont {Deng}}, \bibinfo {author}
  {\bibfnamefont {A.}~\bibnamefont {Cavalleri}}, \ and\ \bibinfo {author}
  {\bibfnamefont {P.~G.}\ \bibnamefont {Radaelli}},\ }\bibfield  {title}
  {\enquote {\bibinfo {title} {The piezochiral effect},}\ }\href {\doibase
  10.1038/s41586-026-10845-5} {\bibfield  {journal} {\bibinfo  {journal}
  {Nature}\ }\textbf {\bibinfo {volume} {656}},\ \bibinfo {pages} {338}
  (\bibinfo {year} {2026})}\BibitemShut {NoStop}%
\bibitem [{\citenamefont {Fava}\ \emph {et~al.}(2025)\citenamefont {Fava},
  \citenamefont {Romero},\ and\ \citenamefont {Bousquet}}]{Fava_2025_PRL}%
  \BibitemOpen
  \bibfield  {author} {\bibinfo {author} {\bibfnamefont {M.}~\bibnamefont
  {Fava}}, \bibinfo {author} {\bibfnamefont {A.~H.}\ \bibnamefont {Romero}}, \
  and\ \bibinfo {author} {\bibfnamefont {E.}~\bibnamefont {Bousquet}},\
  }\bibfield  {title} {\enquote {\bibinfo {title} {Handedness selection and
  hysteresis of chiral orders in crystals},}\ }\href {\doibase
  10.1103/c4v9-nd4b} {\bibfield  {journal} {\bibinfo  {journal} {Phys. Rev.
  Lett.}\ }\textbf {\bibinfo {volume} {135}},\ \bibinfo {pages} {146102}
  (\bibinfo {year} {2025})}\BibitemShut {NoStop}%
\bibitem [{\citenamefont {Song}\ \emph {et~al.}(2026)\citenamefont {Song},
  \citenamefont {Cao}, \citenamefont {Zhai}, \citenamefont {Yang},
  \citenamefont {Yang}, \citenamefont {Bellaiche},\ and\ \citenamefont
  {He}}]{Song_2026_PRL}%
  \BibitemOpen
  \bibfield  {author} {\bibinfo {author} {\bibfnamefont {Y.}~\bibnamefont
  {Song}}, \bibinfo {author} {\bibfnamefont {L.}~\bibnamefont {Cao}}, \bibinfo
  {author} {\bibfnamefont {J.}~\bibnamefont {Zhai}}, \bibinfo {author}
  {\bibfnamefont {Z.}~\bibnamefont {Yang}}, \bibinfo {author} {\bibfnamefont
  {Y.}~\bibnamefont {Yang}}, \bibinfo {author} {\bibfnamefont {L.}~\bibnamefont
  {Bellaiche}}, \ and\ \bibinfo {author} {\bibfnamefont {J.}~\bibnamefont
  {He}},\ }\bibfield  {title} {\enquote {\bibinfo {title} {Hidden chiral
  ferroelectricity in {AgNbO$_3$} perovskite},}\ }\href {\doibase
  10.1103/kbfj-btly} {\bibfield  {journal} {\bibinfo  {journal} {Phys. Rev.
  Lett.}\ }\textbf {\bibinfo {volume} {137}},\ \bibinfo {pages} {036102}
  (\bibinfo {year} {2026})}\BibitemShut {NoStop}%
\bibitem [{\citenamefont {Luo}\ \emph {et~al.}(2026)\citenamefont {Luo},
  \citenamefont {Deng}, \citenamefont {Xie}, \citenamefont {Ji}, \citenamefont
  {Xiang},\ and\ \citenamefont {Bellaiche}}]{Luo_2026_PRB}%
  \BibitemOpen
  \bibfield  {author} {\bibinfo {author} {\bibfnamefont {W.}~\bibnamefont
  {Luo}}, \bibinfo {author} {\bibfnamefont {S.}~\bibnamefont {Deng}}, \bibinfo
  {author} {\bibfnamefont {M.}~\bibnamefont {Xie}}, \bibinfo {author}
  {\bibfnamefont {J.}~\bibnamefont {Ji}}, \bibinfo {author} {\bibfnamefont
  {H.}~\bibnamefont {Xiang}}, \ and\ \bibinfo {author} {\bibfnamefont
  {L.}~\bibnamefont {Bellaiche}},\ }\bibfield  {title} {\enquote {\bibinfo
  {title} {Hidden integer quantum ferroelectricity in chiral tellurium},}\
  }\href {\doibase 10.1103/qr2w-kfc6} {\bibfield  {journal} {\bibinfo
  {journal} {Phys. Rev. B}\ }\textbf {\bibinfo {volume} {114}},\ \bibinfo
  {pages} {194101} (\bibinfo {year} {2026})}\BibitemShut {NoStop}%
\bibitem [{\citenamefont {Shin}\ \emph {et~al.}(2007)\citenamefont {Shin},
  \citenamefont {Grinberg}, \citenamefont {Chen},\ and\ \citenamefont
  {Rappe}}]{Shin_2007_Nature}%
  \BibitemOpen
  \bibfield  {author} {\bibinfo {author} {\bibfnamefont {Y.-H.}\ \bibnamefont
  {Shin}}, \bibinfo {author} {\bibfnamefont {I.}~\bibnamefont {Grinberg}},
  \bibinfo {author} {\bibfnamefont {I.-W.}\ \bibnamefont {Chen}}, \ and\
  \bibinfo {author} {\bibfnamefont {A.~M.}\ \bibnamefont {Rappe}},\ }\bibfield
  {title} {\enquote {\bibinfo {title} {Nucleation and growth mechanism of
  ferroelectric domain-wall motion},}\ }\href {\doibase 10.1038/nature06165}
  {\bibfield  {journal} {\bibinfo  {journal} {Nature}\ }\textbf {\bibinfo
  {volume} {449}},\ \bibinfo {pages} {881} (\bibinfo {year}
  {2007})}\BibitemShut {NoStop}%
\bibitem [{\citenamefont {Liu}\ \emph {et~al.}(2016)\citenamefont {Liu},
  \citenamefont {Grinberg},\ and\ \citenamefont {Rappe}}]{Liu_2016_Nature}%
  \BibitemOpen
  \bibfield  {author} {\bibinfo {author} {\bibfnamefont {S.}~\bibnamefont
  {Liu}}, \bibinfo {author} {\bibfnamefont {I.}~\bibnamefont {Grinberg}}, \
  and\ \bibinfo {author} {\bibfnamefont {A.~M.}\ \bibnamefont {Rappe}},\
  }\bibfield  {title} {\enquote {\bibinfo {title} {Intrinsic ferroelectric
  switching from first principles},}\ }\href {\doibase 10.1038/nature18286}
  {\bibfield  {journal} {\bibinfo  {journal} {Nature}\ }\textbf {\bibinfo
  {volume} {534}},\ \bibinfo {pages} {360} (\bibinfo {year}
  {2016})}\BibitemShut {NoStop}%
\bibitem [{\citenamefont {Fang}\ \emph {et~al.}(2021)\citenamefont {Fang},
  \citenamefont {Wang}, \citenamefont {Wang}, \citenamefont {Zhai},\ and\
  \citenamefont {Huang}}]{Fang_2021_AdvMater}%
  \BibitemOpen
  \bibfield  {author} {\bibinfo {author} {\bibfnamefont {Y.}~\bibnamefont
  {Fang}}, \bibinfo {author} {\bibfnamefont {F.}~\bibnamefont {Wang}}, \bibinfo
  {author} {\bibfnamefont {R.}~\bibnamefont {Wang}}, \bibinfo {author}
  {\bibfnamefont {T.}~\bibnamefont {Zhai}}, \ and\ \bibinfo {author}
  {\bibfnamefont {F.}~\bibnamefont {Huang}},\ }\bibfield  {title} {\enquote
  {\bibinfo {title} {{2D} {NbOI}$_2$: A chiral semiconductor with highly
  in-plane anisotropic electrical and optical properties},}\ }\href {\doibase
  10.1002/adma.202101505} {\bibfield  {journal} {\bibinfo  {journal} {Adv.
  Mater.}\ }\textbf {\bibinfo {volume} {33}},\ \bibinfo {pages} {2101505}
  (\bibinfo {year} {2021})}\BibitemShut {NoStop}%
\bibitem [{\citenamefont {Gutierrez-Amigo}\ \emph {et~al.}(2026)\citenamefont
  {Gutierrez-Amigo}, \citenamefont {Felser}, \citenamefont {Errea},\ and\
  \citenamefont {Vergniory}}]{GutierrezAmigo_2026_PRL}%
  \BibitemOpen
  \bibfield  {author} {\bibinfo {author} {\bibfnamefont {M.}~\bibnamefont
  {Gutierrez-Amigo}}, \bibinfo {author} {\bibfnamefont {C.}~\bibnamefont
  {Felser}}, \bibinfo {author} {\bibfnamefont {I.}~\bibnamefont {Errea}}, \
  and\ \bibinfo {author} {\bibfnamefont {M.~G.}\ \bibnamefont {Vergniory}},\
  }\bibfield  {title} {\enquote {\bibinfo {title} {Emergent chirality and
  enantiomeric selectivity in layered {NbOX}$_2$ crystals},}\ }\href {\doibase
  10.1103/kb6r-zxwq} {\bibfield  {journal} {\bibinfo  {journal} {Phys. Rev.
  Lett.}\ }\textbf {\bibinfo {volume} {136}},\ \bibinfo {pages} {166605}
  (\bibinfo {year} {2026})}\BibitemShut {NoStop}%
\bibitem [{\citenamefont {Jia}\ \emph {et~al.}(2019)\citenamefont {Jia},
  \citenamefont {Zhao}, \citenamefont {Gou}, \citenamefont {Zeng},\ and\
  \citenamefont {Li}}]{Jia_2019_NanoscaleHoriz}%
  \BibitemOpen
  \bibfield  {author} {\bibinfo {author} {\bibfnamefont {Y.}~\bibnamefont
  {Jia}}, \bibinfo {author} {\bibfnamefont {M.}~\bibnamefont {Zhao}}, \bibinfo
  {author} {\bibfnamefont {G.}~\bibnamefont {Gou}}, \bibinfo {author}
  {\bibfnamefont {X.~C.}\ \bibnamefont {Zeng}}, \ and\ \bibinfo {author}
  {\bibfnamefont {J.}~\bibnamefont {Li}},\ }\bibfield  {title} {\enquote
  {\bibinfo {title} {Niobium oxide dihalides {NbOX}$_2$: A new family of
  two-dimensional {{van der Waals}} layered materials with intrinsic
  ferroelectricity and antiferroelectricity},}\ }\href {\doibase
  10.1039/C9NH00208A} {\bibfield  {journal} {\bibinfo  {journal} {Nanoscale
  Horiz.}\ }\textbf {\bibinfo {volume} {4}},\ \bibinfo {pages} {1113} (\bibinfo
  {year} {2019})}\BibitemShut {NoStop}%
\bibitem [{\citenamefont {Liu}\ \emph {et~al.}(2023)\citenamefont {Liu} \emph
  {et~al.}}]{Liu_2023_ACSNano}%
  \BibitemOpen
  \bibfield  {author} {\bibinfo {author} {\bibfnamefont {C.}~\bibnamefont
  {Liu}} \emph {et~al.},\ }\bibfield  {title} {\enquote {\bibinfo {title}
  {Ferroelectricity in niobium oxide dihalides {NbOX}$_2$ ({X} = {Cl}, {I}): A
  macroscopic- to microscopic-scale study},}\ }\href {\doibase
  10.1021/acsnano.2c09267} {\bibfield  {journal} {\bibinfo  {journal} {ACS
  Nano}\ }\textbf {\bibinfo {volume} {17}},\ \bibinfo {pages} {7170} (\bibinfo
  {year} {2023})}\BibitemShut {NoStop}%
\bibitem [{\citenamefont {Chen}\ \emph {et~al.}(2021)\citenamefont {Chen},
  \citenamefont {Hu}, \citenamefont {Zhang}, \citenamefont {Jiang},
  \citenamefont {Hawks},\ and\ \citenamefont {Shi}}]{Chen_2021_APL}%
  \BibitemOpen
  \bibfield  {author} {\bibinfo {author} {\bibfnamefont {Z.}~\bibnamefont
  {Chen}}, \bibinfo {author} {\bibfnamefont {Y.}~\bibnamefont {Hu}}, \bibinfo
  {author} {\bibfnamefont {L.}~\bibnamefont {Zhang}}, \bibinfo {author}
  {\bibfnamefont {J.}~\bibnamefont {Jiang}}, \bibinfo {author} {\bibfnamefont
  {R.}~\bibnamefont {Hawks}}, \ and\ \bibinfo {author} {\bibfnamefont
  {J.}~\bibnamefont {Shi}},\ }\bibfield  {title} {\enquote {\bibinfo {title}
  {Photoactive electrically switchable {{van der Waals}} semiconductor
  {NbOI}$_2$},}\ }\href {\doibase 10.1063/5.0052941} {\bibfield  {journal}
  {\bibinfo  {journal} {Appl. Phys. Lett.}\ }\textbf {\bibinfo {volume}
  {119}},\ \bibinfo {pages} {033103} (\bibinfo {year} {2021})}\BibitemShut
  {NoStop}%
\bibitem [{\citenamefont {Ye}\ \emph {et~al.}(2023)\citenamefont {Ye} \emph
  {et~al.}}]{Ye_2023_NatCommun}%
  \BibitemOpen
  \bibfield  {author} {\bibinfo {author} {\bibfnamefont {L.}~\bibnamefont {Ye}}
  \emph {et~al.},\ }\bibfield  {title} {\enquote {\bibinfo {title}
  {Manipulation of nonlinear optical responses in layered ferroelectric niobium
  oxide dihalides},}\ }\href {\doibase 10.1038/s41467-023-41383-7} {\bibfield
  {journal} {\bibinfo  {journal} {Nat. Commun.}\ }\textbf {\bibinfo {volume}
  {14}},\ \bibinfo {pages} {5911} (\bibinfo {year} {2023})}\BibitemShut
  {NoStop}%
\bibitem [{\citenamefont {Abdelwahab}\ \emph {et~al.}(2022)\citenamefont
  {Abdelwahab} \emph {et~al.}}]{Abdelwahab_2022_NatPhoton}%
  \BibitemOpen
  \bibfield  {author} {\bibinfo {author} {\bibfnamefont {I.}~\bibnamefont
  {Abdelwahab}} \emph {et~al.},\ }\bibfield  {title} {\enquote {\bibinfo
  {title} {Giant second-harmonic generation in ferroelectric {NbOI}$_2$},}\
  }\href {\doibase 10.1038/s41566-022-01021-y} {\bibfield  {journal} {\bibinfo
  {journal} {Nat. Photonics}\ }\textbf {\bibinfo {volume} {16}},\ \bibinfo
  {pages} {644} (\bibinfo {year} {2022})}\BibitemShut {NoStop}%
\bibitem [{\citenamefont {Guo}\ \emph {et~al.}(2023)\citenamefont {Guo} \emph
  {et~al.}}]{Guo_2023_Nature}%
  \BibitemOpen
  \bibfield  {author} {\bibinfo {author} {\bibfnamefont {Q.}~\bibnamefont
  {Guo}} \emph {et~al.},\ }\bibfield  {title} {\enquote {\bibinfo {title}
  {Ultrathin quantum light source with {{van der Waals}} {NbOCl}$_2$
  crystal},}\ }\href {\doibase 10.1038/s41586-022-05393-7} {\bibfield
  {journal} {\bibinfo  {journal} {Nature}\ }\textbf {\bibinfo {volume} {613}},\
  \bibinfo {pages} {53} (\bibinfo {year} {2023})}\BibitemShut {NoStop}%
\bibitem [{\citenamefont {Fu}\ \emph {et~al.}(2024)\citenamefont {Fu} \emph
  {et~al.}}]{Fu_2024_AdvFunctMater}%
  \BibitemOpen
  \bibfield  {author} {\bibinfo {author} {\bibfnamefont {J.}~\bibnamefont {Fu}}
  \emph {et~al.},\ }\bibfield  {title} {\enquote {\bibinfo {title} {Emission
  dipole and pressure-driven tunability of second harmonic generation in {vdWs}
  ferroelectric {NbOI}$_2$},}\ }\href {\doibase 10.1002/adfm.202308207}
  {\bibfield  {journal} {\bibinfo  {journal} {Adv. Funct. Mater.}\ }\textbf
  {\bibinfo {volume} {34}},\ \bibinfo {pages} {2308207} (\bibinfo {year}
  {2024})}\BibitemShut {NoStop}%
\bibitem [{\citenamefont {Zhang}\ \emph {et~al.}(2024)\citenamefont {Zhang},
  \citenamefont {Di}, \citenamefont {Paillard}, \citenamefont {Bellaiche},\
  and\ \citenamefont {Jiang}}]{Zhang_2024_PRB}%
  \BibitemOpen
  \bibfield  {author} {\bibinfo {author} {\bibfnamefont {Z.}~\bibnamefont
  {Zhang}}, \bibinfo {author} {\bibfnamefont {X.}~\bibnamefont {Di}}, \bibinfo
  {author} {\bibfnamefont {C.}~\bibnamefont {Paillard}}, \bibinfo {author}
  {\bibfnamefont {L.}~\bibnamefont {Bellaiche}}, \ and\ \bibinfo {author}
  {\bibfnamefont {Z.}~\bibnamefont {Jiang}},\ }\bibfield  {title} {\enquote
  {\bibinfo {title} {Giant electro-optic and elasto-optic effects in
  ferroelectric {NbOI}$_2$},}\ }\href {\doibase 10.1103/PhysRevB.110.L100101}
  {\bibfield  {journal} {\bibinfo  {journal} {Phys. Rev. B}\ }\textbf {\bibinfo
  {volume} {110}},\ \bibinfo {pages} {L100101} (\bibinfo {year}
  {2024})}\BibitemShut {NoStop}%
\bibitem [{\citenamefont {Dansou}\ \emph {et~al.}(2025)\citenamefont {Dansou},
  \citenamefont {Paillard},\ and\ \citenamefont
  {Bellaiche}}]{Dansou_2025_PRMater}%
  \BibitemOpen
  \bibfield  {author} {\bibinfo {author} {\bibfnamefont {C.}~\bibnamefont
  {Dansou}}, \bibinfo {author} {\bibfnamefont {C.}~\bibnamefont {Paillard}}, \
  and\ \bibinfo {author} {\bibfnamefont {L.}~\bibnamefont {Bellaiche}},\
  }\bibfield  {title} {\enquote {\bibinfo {title} {Photoinduced phase
  transitions and lattice deformation in two-dimensional {NbOX}$_2$ ({X} =
  {Cl}, {Br}, {I})},}\ }\href {\doibase 10.1103/sbcn-pkv4} {\bibfield
  {journal} {\bibinfo  {journal} {Phys. Rev. Mater.}\ }\textbf {\bibinfo
  {volume} {9}},\ \bibinfo {pages} {114001} (\bibinfo {year}
  {2025})}\BibitemShut {NoStop}%
\bibitem [{\citenamefont {Cardenas-Gamboa}\ \emph {et~al.}(2026)\citenamefont
  {Cardenas-Gamboa}, \citenamefont {Gutierrez-Amigo}, \citenamefont {Leonardo},
  \citenamefont {Fiete}, \citenamefont {Ma\~nes}, \citenamefont {van~den
  Brink}, \citenamefont {Felser},\ and\ \citenamefont
  {Vergniory}}]{CardenasGamboa_2026_NPQM}%
  \BibitemOpen
  \bibfield  {author} {\bibinfo {author} {\bibfnamefont {J.}~\bibnamefont
  {Cardenas-Gamboa}}, \bibinfo {author} {\bibfnamefont {M.}~\bibnamefont
  {Gutierrez-Amigo}}, \bibinfo {author} {\bibfnamefont {A.}~\bibnamefont
  {Leonardo}}, \bibinfo {author} {\bibfnamefont {G.~A.}\ \bibnamefont {Fiete}},
  \bibinfo {author} {\bibfnamefont {J.~L.}\ \bibnamefont {Ma\~nes}}, \bibinfo
  {author} {\bibfnamefont {J.}~\bibnamefont {van~den Brink}}, \bibinfo {author}
  {\bibfnamefont {C.}~\bibnamefont {Felser}}, \ and\ \bibinfo {author}
  {\bibfnamefont {M.~G.}\ \bibnamefont {Vergniory}},\ }\bibfield  {title}
  {\enquote {\bibinfo {title} {Photostriction-driven phase transition in
  layered chiral {NbOX}$_2$ crystals: Electrical-field-controlled enantiomer
  selectivity},}\ }\href {\doibase 10.1038/s41535-026-00911-6} {\bibfield
  {journal} {\bibinfo  {journal} {npj Quantum Mater.}\ }\textbf {\bibinfo
  {volume} {11}},\ \bibinfo {pages} {56} (\bibinfo {year} {2026})}\BibitemShut
  {NoStop}%
\bibitem [{\citenamefont {Mao}\ \emph {et~al.}(2026)\citenamefont {Mao},
  \citenamefont {Jia}, \citenamefont {Gou}, \citenamefont {Liu},\ and\
  \citenamefont {Zeng}}]{Mao_2026_CPL}%
  \BibitemOpen
  \bibfield  {author} {\bibinfo {author} {\bibfnamefont {J.}~\bibnamefont
  {Mao}}, \bibinfo {author} {\bibfnamefont {Y.}~\bibnamefont {Jia}}, \bibinfo
  {author} {\bibfnamefont {G.}~\bibnamefont {Gou}}, \bibinfo {author}
  {\bibfnamefont {S.}~\bibnamefont {Liu}}, \ and\ \bibinfo {author}
  {\bibfnamefont {X.~C.}\ \bibnamefont {Zeng}},\ }\bibfield  {title} {\enquote
  {\bibinfo {title} {Enabling intrinsic antiferroelectricity in two-dimensional
  {NbOCl}$_2$: Molecular dynamics simulations based on deep learning
  interatomic potential},}\ }\href {\doibase 10.1088/0256-307X/43/1/010703}
  {\bibfield  {journal} {\bibinfo  {journal} {Chin. Phys. Lett.}\ }\textbf
  {\bibinfo {volume} {43}},\ \bibinfo {pages} {010703} (\bibinfo {year}
  {2026})}\BibitemShut {NoStop}%
\bibitem [{\citenamefont {Hou}\ \emph {et~al.}(2026)\citenamefont {Hou} \emph
  {et~al.}}]{Hou_2026_PRL}%
  \BibitemOpen
  \bibfield  {author} {\bibinfo {author} {\bibfnamefont {Y.}~\bibnamefont
  {Hou}} \emph {et~al.},\ }\bibfield  {title} {\enquote {\bibinfo {title}
  {Strain-tunable competing polar orders in {NbOCl}$_2$},}\ }\href {\doibase
  10.1103/tzk8-nqby} {\bibfield  {journal} {\bibinfo  {journal} {Phys. Rev.
  Lett.}\ }\textbf {\bibinfo {volume} {137}},\ \bibinfo {pages} {216801}
  (\bibinfo {year} {2026})}\BibitemShut {NoStop}%
\bibitem [{SM()}]{SM}%
  \BibitemOpen
  \href@noop {} {}\bibinfo {note} {See Supplemental Material for details of the
  development and validation of the machine-learning potential, the {MD}
  simulations, the {NEB} calculations, and the first-principles calculations
  under finite electric fields as well as the shift-current response. The
  Supplemental Material additionally includes
  Refs.~\cite{PhysRevB.100.014105,PhysRevMaterials.5.053804,Kresse_1996_PRB,Perdew_1996_PRL,Grimme_2006_JCC,phonopy-phono3py-JPCM,ase-paper}.}\BibitemShut
  {Stop}%
\bibitem [{\citenamefont {Shapeev}(2016)}]{Shapeev_2016_MMS}%
  \BibitemOpen
  \bibfield  {author} {\bibinfo {author} {\bibfnamefont {A.~V.}\ \bibnamefont
  {Shapeev}},\ }\bibfield  {title} {\enquote {\bibinfo {title} {Moment tensor
  potentials: A class of systematically improvable interatomic potentials},}\
  }\href {\doibase 10.1137/15M1054183} {\bibfield  {journal} {\bibinfo
  {journal} {Multiscale Model. Simul.}\ }\textbf {\bibinfo {volume} {14}},\
  \bibinfo {pages} {1153--1173} (\bibinfo {year} {2016})}\BibitemShut {NoStop}%
\bibitem [{\citenamefont {Cao}\ \emph {et~al.}(2025)\citenamefont {Cao},
  \citenamefont {Wang}, \citenamefont {Liu}, \citenamefont {Liu}, \citenamefont
  {Ma}, \citenamefont {Franchini}, \citenamefont {Sun}, \citenamefont {Kresse},
  \citenamefont {Chen},\ and\ \citenamefont {Liu}}]{PhysRevLett.134.178001}%
  \BibitemOpen
  \bibfield  {author} {\bibinfo {author} {\bibfnamefont {Yu}~\bibnamefont
  {Cao}}, \bibinfo {author} {\bibfnamefont {Jiantao}\ \bibnamefont {Wang}},
  \bibinfo {author} {\bibfnamefont {Mingfeng}\ \bibnamefont {Liu}}, \bibinfo
  {author} {\bibfnamefont {Yan}\ \bibnamefont {Liu}}, \bibinfo {author}
  {\bibfnamefont {Hui}\ \bibnamefont {Ma}}, \bibinfo {author} {\bibfnamefont
  {Cesare}\ \bibnamefont {Franchini}}, \bibinfo {author} {\bibfnamefont {Yan}\
  \bibnamefont {Sun}}, \bibinfo {author} {\bibfnamefont {Georg}\ \bibnamefont
  {Kresse}}, \bibinfo {author} {\bibfnamefont {Xing-Qiu}\ \bibnamefont {Chen}},
  \ and\ \bibinfo {author} {\bibfnamefont {Peitao}\ \bibnamefont {Liu}},\
  }\bibfield  {title} {\enquote {\bibinfo {title} {Quantum delocalization
  enables water dissociation on {{Ru}}(0001)},}\ }\href {\doibase
  10.1103/PhysRevLett.134.178001} {\bibfield  {journal} {\bibinfo  {journal}
  {Phys. Rev. Lett.}\ }\textbf {\bibinfo {volume} {134}},\ \bibinfo {pages}
  {178001} (\bibinfo {year} {2025})}\BibitemShut {NoStop}%
\bibitem [{\citenamefont {Wang}\ \emph {et~al.}(2025)\citenamefont {Wang},
  \citenamefont {Liu}, \citenamefont {Zhu}, \citenamefont {Liu}, \citenamefont
  {Ma}, \citenamefont {Chen}, \citenamefont {Sun},\ and\ \citenamefont
  {Chen}}]{PhysRevMaterials.9.053805}%
  \BibitemOpen
  \bibfield  {author} {\bibinfo {author} {\bibfnamefont {Jiantao}\ \bibnamefont
  {Wang}}, \bibinfo {author} {\bibfnamefont {Peitao}\ \bibnamefont {Liu}},
  \bibinfo {author} {\bibfnamefont {Heyu}\ \bibnamefont {Zhu}}, \bibinfo
  {author} {\bibfnamefont {Mingfeng}\ \bibnamefont {Liu}}, \bibinfo {author}
  {\bibfnamefont {Hui}\ \bibnamefont {Ma}}, \bibinfo {author} {\bibfnamefont
  {Yun}\ \bibnamefont {Chen}}, \bibinfo {author} {\bibfnamefont {Yan}\
  \bibnamefont {Sun}}, \ and\ \bibinfo {author} {\bibfnamefont {Xing-Qiu}\
  \bibnamefont {Chen}},\ }\bibfield  {title} {\enquote {\bibinfo {title}
  {Efficient moment tensor machine-learning interatomic potential for accurate
  description of defects in {{Ni-Al}} alloys},}\ }\href {\doibase
  10.1103/PhysRevMaterials.9.053805} {\bibfield  {journal} {\bibinfo  {journal}
  {Phys. Rev. Mater.}\ }\textbf {\bibinfo {volume} {9}},\ \bibinfo {pages}
  {053805} (\bibinfo {year} {2025})}\BibitemShut {NoStop}%
\bibitem [{\citenamefont {Thompson}\ \emph {et~al.}(2022)\citenamefont
  {Thompson} \emph {et~al.}}]{Thompson_2022_CPC}%
  \BibitemOpen
  \bibfield  {author} {\bibinfo {author} {\bibfnamefont {A.~P.}\ \bibnamefont
  {Thompson}} \emph {et~al.},\ }\bibfield  {title} {\enquote {\bibinfo {title}
  {{LAMMPS}--a flexible simulation tool for particle-based materials modeling
  at the atomic, meso, and continuum scales},}\ }\href {\doibase
  10.1016/j.cpc.2021.108171} {\bibfield  {journal} {\bibinfo  {journal}
  {Comput. Phys. Commun.}\ }\textbf {\bibinfo {volume} {271}},\ \bibinfo
  {pages} {108171} (\bibinfo {year} {2022})}\BibitemShut {NoStop}%
\bibitem [{\citenamefont {Novikov}\ \emph {et~al.}(2021)\citenamefont
  {Novikov}, \citenamefont {Gubaev}, \citenamefont {Podryabinkin},\ and\
  \citenamefont {Shapeev}}]{Novikov_2021}%
  \BibitemOpen
  \bibfield  {author} {\bibinfo {author} {\bibfnamefont {Ivan~S}\ \bibnamefont
  {Novikov}}, \bibinfo {author} {\bibfnamefont {Konstantin}\ \bibnamefont
  {Gubaev}}, \bibinfo {author} {\bibfnamefont {Evgeny~V}\ \bibnamefont
  {Podryabinkin}}, \ and\ \bibinfo {author} {\bibfnamefont {Alexander~V}\
  \bibnamefont {Shapeev}},\ }\bibfield  {title} {\enquote {\bibinfo {title}
  {The {{MLIP}} package: moment tensor potentials with {{MPI}} and active
  learning},}\ }\href {\doibase 10.1088/2632-2153/abc9fe} {\bibfield  {journal}
  {\bibinfo  {journal} {Machine Learning: Science and Technology}\ }\textbf
  {\bibinfo {volume} {2}},\ \bibinfo {pages} {025002} (\bibinfo {year}
  {2021})}\BibitemShut {NoStop}%
\bibitem [{\citenamefont {Henkelman}\ \emph {et~al.}(2000)\citenamefont
  {Henkelman}, \citenamefont {Uberuaga},\ and\ \citenamefont
  {J{\'o}nsson}}]{Henkelman_2000_CI}%
  \BibitemOpen
  \bibfield  {author} {\bibinfo {author} {\bibfnamefont {G.}~\bibnamefont
  {Henkelman}}, \bibinfo {author} {\bibfnamefont {B.~P.}\ \bibnamefont
  {Uberuaga}}, \ and\ \bibinfo {author} {\bibfnamefont {H.}~\bibnamefont
  {J{\'o}nsson}},\ }\bibfield  {title} {\enquote {\bibinfo {title} {A climbing
  image nudged elastic band method for finding saddle points and minimum energy
  paths},}\ }\href {\doibase 10.1063/1.1329672} {\bibfield  {journal} {\bibinfo
   {journal} {J. Chem. Phys.}\ }\textbf {\bibinfo {volume} {113}},\ \bibinfo
  {pages} {9901--9904} (\bibinfo {year} {2000})}\BibitemShut {NoStop}%
\bibitem [{\citenamefont {Henkelman}\ and\ \citenamefont
  {J{\'o}nsson}(2000)}]{Henkelman_2000_JCP}%
  \BibitemOpen
  \bibfield  {author} {\bibinfo {author} {\bibfnamefont {G.}~\bibnamefont
  {Henkelman}}\ and\ \bibinfo {author} {\bibfnamefont {H.}~\bibnamefont
  {J{\'o}nsson}},\ }\bibfield  {title} {\enquote {\bibinfo {title} {Improved
  tangent estimate in the nudged elastic band method for finding minimum energy
  paths and saddle points},}\ }\href {\doibase 10.1063/1.1323224} {\bibfield
  {journal} {\bibinfo  {journal} {J. Chem. Phys.}\ }\textbf {\bibinfo {volume}
  {113}},\ \bibinfo {pages} {9978} (\bibinfo {year} {2000})}\BibitemShut
  {NoStop}%
\bibitem [{\citenamefont {Souza}\ \emph {et~al.}(2002)\citenamefont {Souza},
  \citenamefont {{\'I}\~{n}iguez},\ and\ \citenamefont
  {Vanderbilt}}]{Souza_2002_PRL}%
  \BibitemOpen
  \bibfield  {author} {\bibinfo {author} {\bibfnamefont {I.}~\bibnamefont
  {Souza}}, \bibinfo {author} {\bibfnamefont {J.}~\bibnamefont
  {{\'I}\~{n}iguez}}, \ and\ \bibinfo {author} {\bibfnamefont {D.}~\bibnamefont
  {Vanderbilt}},\ }\bibfield  {title} {\enquote {\bibinfo {title}
  {First-principles approach to insulators in finite electric fields},}\ }\href
  {\doibase 10.1103/PhysRevLett.89.117602} {\bibfield  {journal} {\bibinfo
  {journal} {Phys. Rev. Lett.}\ }\textbf {\bibinfo {volume} {89}},\ \bibinfo
  {pages} {117602} (\bibinfo {year} {2002})}\BibitemShut {NoStop}%
\bibitem [{\citenamefont {Umari}\ and\ \citenamefont
  {Pasquarello}(2002)}]{PhysRevLett.89.157602}%
  \BibitemOpen
  \bibfield  {author} {\bibinfo {author} {\bibfnamefont {P.}~\bibnamefont
  {Umari}}\ and\ \bibinfo {author} {\bibfnamefont {Alfredo}\ \bibnamefont
  {Pasquarello}},\ }\bibfield  {title} {\enquote {\bibinfo {title} {Ab initio
  molecular dynamics in a finite homogeneous electric field},}\ }\href
  {\doibase 10.1103/PhysRevLett.89.157602} {\bibfield  {journal} {\bibinfo
  {journal} {Phys. Rev. Lett.}\ }\textbf {\bibinfo {volume} {89}},\ \bibinfo
  {pages} {157602} (\bibinfo {year} {2002})}\BibitemShut {NoStop}%
\bibitem [{\citenamefont {Liu}\ \emph {et~al.}(2027)\citenamefont {Liu},
  \citenamefont {Marsman}, \citenamefont {Kresse},\ and\ \citenamefont
  {Franchini}}]{LIU2027115271}%
  \BibitemOpen
  \bibfield  {author} {\bibinfo {author} {\bibfnamefont {Peitao}\ \bibnamefont
  {Liu}}, \bibinfo {author} {\bibfnamefont {Martijn}\ \bibnamefont {Marsman}},
  \bibinfo {author} {\bibfnamefont {Georg}\ \bibnamefont {Kresse}}, \ and\
  \bibinfo {author} {\bibfnamefont {Cesare}\ \bibnamefont {Franchini}},\
  }\bibfield  {title} {\enquote {\bibinfo {title} {Assessment of
  electric-field-induced forces for bulk solids within the projector-augmented
  wave method},}\ }\href {\doibase 10.1016/j.commatsci.2026.115271} {\bibfield
  {journal} {\bibinfo  {journal} {Computational Materials Science}\ }\textbf
  {\bibinfo {volume} {277}},\ \bibinfo {pages} {115271} (\bibinfo {year}
  {2027})}\BibitemShut {NoStop}%
\bibitem [{\citenamefont {Sipe}\ and\ \citenamefont
  {Shkrebtii}(2000)}]{Sipe_2000_PRB}%
  \BibitemOpen
  \bibfield  {author} {\bibinfo {author} {\bibfnamefont {J.~E.}\ \bibnamefont
  {Sipe}}\ and\ \bibinfo {author} {\bibfnamefont {A.~I.}\ \bibnamefont
  {Shkrebtii}},\ }\bibfield  {title} {\enquote {\bibinfo {title} {Second-order
  optical response in semiconductors},}\ }\href {\doibase
  10.1103/PhysRevB.61.5337} {\bibfield  {journal} {\bibinfo  {journal} {Phys.
  Rev. B}\ }\textbf {\bibinfo {volume} {61}},\ \bibinfo {pages} {5337}
  (\bibinfo {year} {2000})}\BibitemShut {NoStop}%
\bibitem [{\citenamefont {Young}\ and\ \citenamefont
  {Rappe}(2012)}]{Young_2012_PRL}%
  \BibitemOpen
  \bibfield  {author} {\bibinfo {author} {\bibfnamefont {S.~M.}\ \bibnamefont
  {Young}}\ and\ \bibinfo {author} {\bibfnamefont {A.~M.}\ \bibnamefont
  {Rappe}},\ }\bibfield  {title} {\enquote {\bibinfo {title} {First principles
  calculation of the shift current photovoltaic effect in ferroelectrics},}\
  }\href {\doibase 10.1103/PhysRevLett.109.116601} {\bibfield  {journal}
  {\bibinfo  {journal} {Phys. Rev. Lett.}\ }\textbf {\bibinfo {volume} {109}},\
  \bibinfo {pages} {116601} (\bibinfo {year} {2012})}\BibitemShut {NoStop}%
\bibitem [{\citenamefont {Mostofi}\ \emph {et~al.}(2014)\citenamefont
  {Mostofi}, \citenamefont {Yates}, \citenamefont {Pizzi}, \citenamefont {Lee},
  \citenamefont {Souza}, \citenamefont {Vanderbilt},\ and\ \citenamefont
  {Marzari}}]{Mostofi_2014_CPC}%
  \BibitemOpen
  \bibfield  {author} {\bibinfo {author} {\bibfnamefont {A.~A.}\ \bibnamefont
  {Mostofi}}, \bibinfo {author} {\bibfnamefont {J.~R.}\ \bibnamefont {Yates}},
  \bibinfo {author} {\bibfnamefont {G.}~\bibnamefont {Pizzi}}, \bibinfo
  {author} {\bibfnamefont {Y.-S.}\ \bibnamefont {Lee}}, \bibinfo {author}
  {\bibfnamefont {I.}~\bibnamefont {Souza}}, \bibinfo {author} {\bibfnamefont
  {D.}~\bibnamefont {Vanderbilt}}, \ and\ \bibinfo {author} {\bibfnamefont
  {N.}~\bibnamefont {Marzari}},\ }\bibfield  {title} {\enquote {\bibinfo
  {title} {An updated version of {Wannier90}: A tool for obtaining
  maximally-localized {{Wannier}} functions},}\ }\href {\doibase
  10.1016/j.cpc.2014.05.003} {\bibfield  {journal} {\bibinfo  {journal}
  {Comput. Phys. Commun.}\ }\textbf {\bibinfo {volume} {185}},\ \bibinfo
  {pages} {2309} (\bibinfo {year} {2014})}\BibitemShut {NoStop}%
\bibitem [{\citenamefont {Iba{\~n}ez-Azpiroz}\ \emph
  {et~al.}(2018)\citenamefont {Iba{\~n}ez-Azpiroz}, \citenamefont {Tsirkin},\
  and\ \citenamefont {Souza}}]{IbanezAzpiroz_2018_PRB}%
  \BibitemOpen
  \bibfield  {author} {\bibinfo {author} {\bibfnamefont {Julen}\ \bibnamefont
  {Iba{\~n}ez-Azpiroz}}, \bibinfo {author} {\bibfnamefont {Stepan~S.}\
  \bibnamefont {Tsirkin}}, \ and\ \bibinfo {author} {\bibfnamefont {Ivo}\
  \bibnamefont {Souza}},\ }\bibfield  {title} {\enquote {\bibinfo {title} {Ab
  initio calculation of the shift photocurrent by {Wannier} interpolation},}\
  }\href {\doibase 10.1103/PhysRevB.97.245143} {\bibfield  {journal} {\bibinfo
  {journal} {Phys. Rev. B}\ }\textbf {\bibinfo {volume} {97}},\ \bibinfo
  {pages} {245143} (\bibinfo {year} {2018})}\BibitemShut {NoStop}%
\bibitem [{\citenamefont {Huang}\ \emph {et~al.}(2024)\citenamefont {Huang},
  \citenamefont {Luo}, \citenamefont {Qiao}, \citenamefont {Yao}, \citenamefont
  {Huang}, \citenamefont {Wang}, \citenamefont {Bao},\ and\ \citenamefont
  {Qi}}]{Huang_2024_SmallSci}%
  \BibitemOpen
  \bibfield  {author} {\bibinfo {author} {\bibfnamefont {M.}~\bibnamefont
  {Huang}}, \bibinfo {author} {\bibfnamefont {S.}~\bibnamefont {Luo}}, \bibinfo
  {author} {\bibfnamefont {H.}~\bibnamefont {Qiao}}, \bibinfo {author}
  {\bibfnamefont {B.}~\bibnamefont {Yao}}, \bibinfo {author} {\bibfnamefont
  {Z.}~\bibnamefont {Huang}}, \bibinfo {author} {\bibfnamefont
  {Z.}~\bibnamefont {Wang}}, \bibinfo {author} {\bibfnamefont {Q.}~\bibnamefont
  {Bao}}, \ and\ \bibinfo {author} {\bibfnamefont {X.}~\bibnamefont {Qi}},\
  }\bibfield  {title} {\enquote {\bibinfo {title} {Ferroelectric polarization
  enhanced photodetector based on layered {NbOCl}$_2$},}\ }\href {\doibase
  10.1002/smsc.202300246} {\bibfield  {journal} {\bibinfo  {journal} {Small
  Sci.}\ }\textbf {\bibinfo {volume} {4}},\ \bibinfo {pages} {2300246}
  (\bibinfo {year} {2024})}\BibitemShut {NoStop}%
\bibitem [{\citenamefont {Jinnouchi}\ \emph {et~al.}(2019)\citenamefont
  {Jinnouchi}, \citenamefont {Karsai},\ and\ \citenamefont
  {Kresse}}]{PhysRevB.100.014105}%
  \BibitemOpen
  \bibfield  {author} {\bibinfo {author} {\bibfnamefont {Ryosuke}\ \bibnamefont
  {Jinnouchi}}, \bibinfo {author} {\bibfnamefont {Ferenc}\ \bibnamefont
  {Karsai}}, \ and\ \bibinfo {author} {\bibfnamefont {Georg}\ \bibnamefont
  {Kresse}},\ }\bibfield  {title} {\enquote {\bibinfo {title} {On-the-fly
  machine learning force field generation: Application to melting points},}\
  }\href {\doibase 10.1103/PhysRevB.100.014105} {\bibfield  {journal} {\bibinfo
   {journal} {Phys. Rev. B}\ }\textbf {\bibinfo {volume} {100}},\ \bibinfo
  {pages} {014105} (\bibinfo {year} {2019})}\BibitemShut {NoStop}%
\bibitem [{\citenamefont {Liu}\ \emph {et~al.}(2021)\citenamefont {Liu},
  \citenamefont {Verdi}, \citenamefont {Karsai},\ and\ \citenamefont
  {Kresse}}]{PhysRevMaterials.5.053804}%
  \BibitemOpen
  \bibfield  {author} {\bibinfo {author} {\bibfnamefont {Peitao}\ \bibnamefont
  {Liu}}, \bibinfo {author} {\bibfnamefont {Carla}\ \bibnamefont {Verdi}},
  \bibinfo {author} {\bibfnamefont {Ferenc}\ \bibnamefont {Karsai}}, \ and\
  \bibinfo {author} {\bibfnamefont {Georg}\ \bibnamefont {Kresse}},\ }\bibfield
   {title} {\enquote {\bibinfo {title} {$\alpha$-$\beta$ phase transition of
  zirconium predicted by on-the-fly machine-learned force field},}\ }\href
  {\doibase 10.1103/PhysRevMaterials.5.053804} {\bibfield  {journal} {\bibinfo
  {journal} {Phys. Rev. Mater.}\ }\textbf {\bibinfo {volume} {5}},\ \bibinfo
  {pages} {053804} (\bibinfo {year} {2021})}\BibitemShut {NoStop}%
\bibitem [{\citenamefont {Kresse}\ and\ \citenamefont
  {Furthm{\"u}ller}(1996)}]{Kresse_1996_PRB}%
  \BibitemOpen
  \bibfield  {author} {\bibinfo {author} {\bibfnamefont {G.}~\bibnamefont
  {Kresse}}\ and\ \bibinfo {author} {\bibfnamefont {J.}~\bibnamefont
  {Furthm{\"u}ller}},\ }\bibfield  {title} {\enquote {\bibinfo {title}
  {Efficient iterative schemes for ab initio total-energy calculations using a
  plane-wave basis set},}\ }\href {\doibase 10.1103/PhysRevB.54.11169}
  {\bibfield  {journal} {\bibinfo  {journal} {Phys. Rev. B}\ }\textbf {\bibinfo
  {volume} {54}},\ \bibinfo {pages} {11169} (\bibinfo {year}
  {1996})}\BibitemShut {NoStop}%
\bibitem [{\citenamefont {Perdew}\ \emph {et~al.}(1996)\citenamefont {Perdew},
  \citenamefont {Burke},\ and\ \citenamefont {Ernzerhof}}]{Perdew_1996_PRL}%
  \BibitemOpen
  \bibfield  {author} {\bibinfo {author} {\bibfnamefont {J.~P.}\ \bibnamefont
  {Perdew}}, \bibinfo {author} {\bibfnamefont {K.}~\bibnamefont {Burke}}, \
  and\ \bibinfo {author} {\bibfnamefont {M.}~\bibnamefont {Ernzerhof}},\
  }\bibfield  {title} {\enquote {\bibinfo {title} {Generalized gradient
  approximation made simple},}\ }\href {\doibase 10.1103/PhysRevLett.77.3865}
  {\bibfield  {journal} {\bibinfo  {journal} {Phys. Rev. Lett.}\ }\textbf
  {\bibinfo {volume} {77}},\ \bibinfo {pages} {3865} (\bibinfo {year}
  {1996})}\BibitemShut {NoStop}%
\bibitem [{\citenamefont {Grimme}(2006)}]{Grimme_2006_JCC}%
  \BibitemOpen
  \bibfield  {author} {\bibinfo {author} {\bibfnamefont {S.}~\bibnamefont
  {Grimme}},\ }\bibfield  {title} {\enquote {\bibinfo {title} {Semiempirical
  {GGA}-type density functional constructed with a long-range dispersion
  correction},}\ }\href {\doibase 10.1002/jcc.20495} {\bibfield  {journal}
  {\bibinfo  {journal} {J. Comput. Chem.}\ }\textbf {\bibinfo {volume} {27}},\
  \bibinfo {pages} {1787} (\bibinfo {year} {2006})}\BibitemShut {NoStop}%
\bibitem [{\citenamefont {Togo}\ \emph {et~al.}(2023)\citenamefont {Togo},
  \citenamefont {Chaput}, \citenamefont {Tadano},\ and\ \citenamefont
  {Tanaka}}]{phonopy-phono3py-JPCM}%
  \BibitemOpen
  \bibfield  {author} {\bibinfo {author} {\bibfnamefont {Atsushi}\ \bibnamefont
  {Togo}}, \bibinfo {author} {\bibfnamefont {Laurent}\ \bibnamefont {Chaput}},
  \bibinfo {author} {\bibfnamefont {Terumasa}\ \bibnamefont {Tadano}}, \ and\
  \bibinfo {author} {\bibfnamefont {Isao}\ \bibnamefont {Tanaka}},\ }\bibfield
  {title} {\enquote {\bibinfo {title} {Implementation strategies in phonopy and
  phono3py},}\ }\href {\doibase 10.1088/1361-648X/acd831} {\bibfield  {journal}
  {\bibinfo  {journal} {J. Phys. Condens. Matter}\ }\textbf {\bibinfo {volume}
  {35}},\ \bibinfo {pages} {353001} (\bibinfo {year} {2023})}\BibitemShut
  {NoStop}%
\bibitem [{\citenamefont {Larsen}\ \emph {et~al.}(2017)\citenamefont {Larsen},
  \citenamefont {Mortensen}, \citenamefont {Blomqvist}, \citenamefont
  {Castelli}, \citenamefont {Christensen}, \citenamefont {Du{\l}ak},
  \citenamefont {Friis}, \citenamefont {Groves}, \citenamefont {Hammer},
  \citenamefont {Hargus}, \citenamefont {Hermes}, \citenamefont {Jennings},
  \citenamefont {Jensen}, \citenamefont {Kermode}, \citenamefont {Kitchin},
  \citenamefont {Kolsbjerg}, \citenamefont {Kubal}, \citenamefont {Kaasbjerg},
  \citenamefont {Lysgaard}, \citenamefont {Maronsson}, \citenamefont {Maxson},
  \citenamefont {Olsen}, \citenamefont {Pastewka}, \citenamefont {Peterson},
  \citenamefont {Rostgaard}, \citenamefont {Schi{\o}tz}, \citenamefont
  {Sch\"{u}tt}, \citenamefont {Strange}, \citenamefont {Thygesen},
  \citenamefont {Vegge}, \citenamefont {Vilhelmsen}, \citenamefont {Walter},
  \citenamefont {Zeng},\ and\ \citenamefont {Jacobsen}}]{ase-paper}%
  \BibitemOpen
  \bibfield  {author} {\bibinfo {author} {\bibfnamefont {Ask~Hjorth}\
  \bibnamefont {Larsen}}, \bibinfo {author} {\bibfnamefont {Jens~J{\o}rgen}\
  \bibnamefont {Mortensen}}, \bibinfo {author} {\bibfnamefont {Jakob}\
  \bibnamefont {Blomqvist}}, \bibinfo {author} {\bibfnamefont {Ivano~E}\
  \bibnamefont {Castelli}}, \bibinfo {author} {\bibfnamefont {Rune}\
  \bibnamefont {Christensen}}, \bibinfo {author} {\bibfnamefont {Marcin}\
  \bibnamefont {Du{\l}ak}}, \bibinfo {author} {\bibfnamefont {Jesper}\
  \bibnamefont {Friis}}, \bibinfo {author} {\bibfnamefont {Michael~N}\
  \bibnamefont {Groves}}, \bibinfo {author} {\bibfnamefont {Bj{\o}rk}\
  \bibnamefont {Hammer}}, \bibinfo {author} {\bibfnamefont {Cory}\ \bibnamefont
  {Hargus}}, \bibinfo {author} {\bibfnamefont {Eric~D}\ \bibnamefont {Hermes}},
  \bibinfo {author} {\bibfnamefont {Paul~C}\ \bibnamefont {Jennings}}, \bibinfo
  {author} {\bibfnamefont {Peter~Bjerre}\ \bibnamefont {Jensen}}, \bibinfo
  {author} {\bibfnamefont {James}\ \bibnamefont {Kermode}}, \bibinfo {author}
  {\bibfnamefont {John~R}\ \bibnamefont {Kitchin}}, \bibinfo {author}
  {\bibfnamefont {Esben~Leonhard}\ \bibnamefont {Kolsbjerg}}, \bibinfo {author}
  {\bibfnamefont {Joseph}\ \bibnamefont {Kubal}}, \bibinfo {author}
  {\bibfnamefont {Kristen}\ \bibnamefont {Kaasbjerg}}, \bibinfo {author}
  {\bibfnamefont {Steen}\ \bibnamefont {Lysgaard}}, \bibinfo {author}
  {\bibfnamefont {J\'{o}n~Bergmann}\ \bibnamefont {Maronsson}}, \bibinfo
  {author} {\bibfnamefont {Tristan}\ \bibnamefont {Maxson}}, \bibinfo {author}
  {\bibfnamefont {Thomas}\ \bibnamefont {Olsen}}, \bibinfo {author}
  {\bibfnamefont {Lars}\ \bibnamefont {Pastewka}}, \bibinfo {author}
  {\bibfnamefont {Andrew}\ \bibnamefont {Peterson}}, \bibinfo {author}
  {\bibfnamefont {Carsten}\ \bibnamefont {Rostgaard}}, \bibinfo {author}
  {\bibfnamefont {Jakob}\ \bibnamefont {Schi{\o}tz}}, \bibinfo {author}
  {\bibfnamefont {Ole}\ \bibnamefont {Sch\"{u}tt}}, \bibinfo {author}
  {\bibfnamefont {Mikkel}\ \bibnamefont {Strange}}, \bibinfo {author}
  {\bibfnamefont {Kristian~S}\ \bibnamefont {Thygesen}}, \bibinfo {author}
  {\bibfnamefont {Tejs}\ \bibnamefont {Vegge}}, \bibinfo {author}
  {\bibfnamefont {Lasse}\ \bibnamefont {Vilhelmsen}}, \bibinfo {author}
  {\bibfnamefont {Michael}\ \bibnamefont {Walter}}, \bibinfo {author}
  {\bibfnamefont {Zhenhua}\ \bibnamefont {Zeng}}, \ and\ \bibinfo {author}
  {\bibfnamefont {Karsten~W}\ \bibnamefont {Jacobsen}},\ }\bibfield  {title}
  {\enquote {\bibinfo {title} {The atomic simulation environment---a {Python}
  library for working with atoms},}\ }\href
  {http://stacks.iop.org/0953-8984/29/i=27/a=273002} {\bibfield  {journal}
  {\bibinfo  {journal} {Journal of Physics: Condensed Matter}\ }\textbf
  {\bibinfo {volume} {29}},\ \bibinfo {pages} {273002} (\bibinfo {year}
  {2017})}\BibitemShut {NoStop}%
\end{thebibliography}%


\begin{thebibliography}{21}%
\makeatletter
\providecommand \@ifxundefined [1]{%
 \@ifx{#1\undefined}
}%
\providecommand \@ifnum [1]{%
 \ifnum #1\expandafter \@firstoftwo
 \else \expandafter \@secondoftwo
 \fi
}%
\providecommand \@ifx [1]{%
 \ifx #1\expandafter \@firstoftwo
 \else \expandafter \@secondoftwo
 \fi
}%
\providecommand \natexlab [1]{#1}%
\providecommand \enquote  [1]{``#1''}%
\providecommand \bibnamefont  [1]{#1}%
\providecommand \bibfnamefont [1]{#1}%
\providecommand \citenamefont [1]{#1}%
\providecommand \href@noop [0]{\@secondoftwo}%
\providecommand \href [0]{\begingroup \@sanitize@url \@href}%
\providecommand \@href[1]{\@@startlink{#1}\@@href}%
\providecommand \@@href[1]{\endgroup#1\@@endlink}%
\providecommand \@sanitize@url [0]{\catcode `\\12\catcode `\$12\catcode
  `\&12\catcode `\#12\catcode `\^12\catcode `\_12\catcode `\%12\relax}%
\providecommand \@@startlink[1]{}%
\providecommand \@@endlink[0]{}%
\providecommand \url  [0]{\begingroup\@sanitize@url \@url }%
\providecommand \@url [1]{\endgroup\@href {#1}{\urlprefix }}%
\providecommand \urlprefix  [0]{URL }%
\providecommand \Eprint [0]{\href }%
\providecommand \doibase [0]{http://dx.doi.org/}%
\providecommand \selectlanguage [0]{\@gobble}%
\providecommand \bibinfo  [0]{\@secondoftwo}%
\providecommand \bibfield  [0]{\@secondoftwo}%
\providecommand \translation [1]{[#1]}%
\providecommand \BibitemOpen [0]{}%
\providecommand \bibitemStop [0]{}%
\providecommand \bibitemNoStop [0]{.\EOS\space}%
\providecommand \EOS [0]{\spacefactor3000\relax}%
\providecommand \BibitemShut  [1]{\csname bibitem#1\endcsname}%
\let\auto@bib@innerbib\@empty
\bibitem [{\citenamefont {Shapeev}(2016)}]{Shapeev_2016_MMS}%
  \BibitemOpen
  \bibfield  {author} {\bibinfo {author} {\bibfnamefont {A.~V.}\ \bibnamefont
  {Shapeev}},\ }\bibfield  {title} {\enquote {\bibinfo {title} {Moment tensor
  potentials: A class of systematically improvable interatomic potentials},}\
  }\href {\doibase 10.1137/15M1054183} {\bibfield  {journal} {\bibinfo
  {journal} {Multiscale Model. Simul.}\ }\textbf {\bibinfo {volume} {14}},\
  \bibinfo {pages} {1153--1173} (\bibinfo {year} {2016})}\BibitemShut {NoStop}%
\bibitem [{\citenamefont {Cao}\ \emph {et~al.}(2025)\citenamefont {Cao},
  \citenamefont {Wang}, \citenamefont {Liu}, \citenamefont {Liu}, \citenamefont
  {Ma}, \citenamefont {Franchini}, \citenamefont {Sun}, \citenamefont {Kresse},
  \citenamefont {Chen},\ and\ \citenamefont {Liu}}]{PhysRevLett.134.178001}%
  \BibitemOpen
  \bibfield  {author} {\bibinfo {author} {\bibfnamefont {Yu}~\bibnamefont
  {Cao}}, \bibinfo {author} {\bibfnamefont {Jiantao}\ \bibnamefont {Wang}},
  \bibinfo {author} {\bibfnamefont {Mingfeng}\ \bibnamefont {Liu}}, \bibinfo
  {author} {\bibfnamefont {Yan}\ \bibnamefont {Liu}}, \bibinfo {author}
  {\bibfnamefont {Hui}\ \bibnamefont {Ma}}, \bibinfo {author} {\bibfnamefont
  {Cesare}\ \bibnamefont {Franchini}}, \bibinfo {author} {\bibfnamefont {Yan}\
  \bibnamefont {Sun}}, \bibinfo {author} {\bibfnamefont {Georg}\ \bibnamefont
  {Kresse}}, \bibinfo {author} {\bibfnamefont {Xing-Qiu}\ \bibnamefont {Chen}},
  \ and\ \bibinfo {author} {\bibfnamefont {Peitao}\ \bibnamefont {Liu}},\
  }\bibfield  {title} {\enquote {\bibinfo {title} {Quantum delocalization
  enables water dissociation on {{Ru}}(0001)},}\ }\href {\doibase
  10.1103/PhysRevLett.134.178001} {\bibfield  {journal} {\bibinfo  {journal}
  {Phys. Rev. Lett.}\ }\textbf {\bibinfo {volume} {134}},\ \bibinfo {pages}
  {178001} (\bibinfo {year} {2025})}\BibitemShut {NoStop}%
\bibitem [{\citenamefont {Wang}\ \emph {et~al.}(2025)\citenamefont {Wang},
  \citenamefont {Liu}, \citenamefont {Zhu}, \citenamefont {Liu}, \citenamefont
  {Ma}, \citenamefont {Chen}, \citenamefont {Sun},\ and\ \citenamefont
  {Chen}}]{PhysRevMaterials.9.053805}%
  \BibitemOpen
  \bibfield  {author} {\bibinfo {author} {\bibfnamefont {Jiantao}\ \bibnamefont
  {Wang}}, \bibinfo {author} {\bibfnamefont {Peitao}\ \bibnamefont {Liu}},
  \bibinfo {author} {\bibfnamefont {Heyu}\ \bibnamefont {Zhu}}, \bibinfo
  {author} {\bibfnamefont {Mingfeng}\ \bibnamefont {Liu}}, \bibinfo {author}
  {\bibfnamefont {Hui}\ \bibnamefont {Ma}}, \bibinfo {author} {\bibfnamefont
  {Yun}\ \bibnamefont {Chen}}, \bibinfo {author} {\bibfnamefont {Yan}\
  \bibnamefont {Sun}}, \ and\ \bibinfo {author} {\bibfnamefont {Xing-Qiu}\
  \bibnamefont {Chen}},\ }\bibfield  {title} {\enquote {\bibinfo {title}
  {Efficient moment tensor machine-learning interatomic potential for accurate
  description of defects in {{Ni-Al}} alloys},}\ }\href {\doibase
  10.1103/PhysRevMaterials.9.053805} {\bibfield  {journal} {\bibinfo  {journal}
  {Phys. Rev. Mater.}\ }\textbf {\bibinfo {volume} {9}},\ \bibinfo {pages}
  {053805} (\bibinfo {year} {2025})}\BibitemShut {NoStop}%
\bibitem [{\citenamefont {Jinnouchi}\ \emph {et~al.}(2019)\citenamefont
  {Jinnouchi}, \citenamefont {Karsai},\ and\ \citenamefont
  {Kresse}}]{PhysRevB.100.014105}%
  \BibitemOpen
  \bibfield  {author} {\bibinfo {author} {\bibfnamefont {Ryosuke}\ \bibnamefont
  {Jinnouchi}}, \bibinfo {author} {\bibfnamefont {Ferenc}\ \bibnamefont
  {Karsai}}, \ and\ \bibinfo {author} {\bibfnamefont {Georg}\ \bibnamefont
  {Kresse}},\ }\bibfield  {title} {\enquote {\bibinfo {title} {On-the-fly
  machine learning force field generation: Application to melting points},}\
  }\href {\doibase 10.1103/PhysRevB.100.014105} {\bibfield  {journal} {\bibinfo
   {journal} {Phys. Rev. B}\ }\textbf {\bibinfo {volume} {100}},\ \bibinfo
  {pages} {014105} (\bibinfo {year} {2019})}\BibitemShut {NoStop}%
\bibitem [{\citenamefont {Liu}\ \emph {et~al.}(2021)\citenamefont {Liu},
  \citenamefont {Verdi}, \citenamefont {Karsai},\ and\ \citenamefont
  {Kresse}}]{PhysRevMaterials.5.053804}%
  \BibitemOpen
  \bibfield  {author} {\bibinfo {author} {\bibfnamefont {Peitao}\ \bibnamefont
  {Liu}}, \bibinfo {author} {\bibfnamefont {Carla}\ \bibnamefont {Verdi}},
  \bibinfo {author} {\bibfnamefont {Ferenc}\ \bibnamefont {Karsai}}, \ and\
  \bibinfo {author} {\bibfnamefont {Georg}\ \bibnamefont {Kresse}},\ }\bibfield
   {title} {\enquote {\bibinfo {title} {$\alpha$-$\beta$ phase transition of
  zirconium predicted by on-the-fly machine-learned force field},}\ }\href
  {\doibase 10.1103/PhysRevMaterials.5.053804} {\bibfield  {journal} {\bibinfo
  {journal} {Phys. Rev. Mater.}\ }\textbf {\bibinfo {volume} {5}},\ \bibinfo
  {pages} {053804} (\bibinfo {year} {2021})}\BibitemShut {NoStop}%
\bibitem [{\citenamefont {Kresse}\ and\ \citenamefont
  {Furthm{\"u}ller}(1996)}]{Kresse_1996_PRB}%
  \BibitemOpen
  \bibfield  {author} {\bibinfo {author} {\bibfnamefont {G.}~\bibnamefont
  {Kresse}}\ and\ \bibinfo {author} {\bibfnamefont {J.}~\bibnamefont
  {Furthm{\"u}ller}},\ }\bibfield  {title} {\enquote {\bibinfo {title}
  {Efficient iterative schemes for ab initio total-energy calculations using a
  plane-wave basis set},}\ }\href {\doibase 10.1103/PhysRevB.54.11169}
  {\bibfield  {journal} {\bibinfo  {journal} {Phys. Rev. B}\ }\textbf {\bibinfo
  {volume} {54}},\ \bibinfo {pages} {11169} (\bibinfo {year}
  {1996})}\BibitemShut {NoStop}%
\bibitem [{\citenamefont {Perdew}\ \emph {et~al.}(1996)\citenamefont {Perdew},
  \citenamefont {Burke},\ and\ \citenamefont {Ernzerhof}}]{Perdew_1996_PRL}%
  \BibitemOpen
  \bibfield  {author} {\bibinfo {author} {\bibfnamefont {J.~P.}\ \bibnamefont
  {Perdew}}, \bibinfo {author} {\bibfnamefont {K.}~\bibnamefont {Burke}}, \
  and\ \bibinfo {author} {\bibfnamefont {M.}~\bibnamefont {Ernzerhof}},\
  }\bibfield  {title} {\enquote {\bibinfo {title} {Generalized gradient
  approximation made simple},}\ }\href {\doibase 10.1103/PhysRevLett.77.3865}
  {\bibfield  {journal} {\bibinfo  {journal} {Phys. Rev. Lett.}\ }\textbf
  {\bibinfo {volume} {77}},\ \bibinfo {pages} {3865} (\bibinfo {year}
  {1996})}\BibitemShut {NoStop}%
\bibitem [{\citenamefont {Grimme}(2006)}]{Grimme_2006_JCC}%
  \BibitemOpen
  \bibfield  {author} {\bibinfo {author} {\bibfnamefont {S.}~\bibnamefont
  {Grimme}},\ }\bibfield  {title} {\enquote {\bibinfo {title} {Semiempirical
  {GGA}-type density functional constructed with a long-range dispersion
  correction},}\ }\href {\doibase 10.1002/jcc.20495} {\bibfield  {journal}
  {\bibinfo  {journal} {J. Comput. Chem.}\ }\textbf {\bibinfo {volume} {27}},\
  \bibinfo {pages} {1787} (\bibinfo {year} {2006})}\BibitemShut {NoStop}%
\bibitem [{\citenamefont {Togo}\ \emph {et~al.}(2023)\citenamefont {Togo},
  \citenamefont {Chaput}, \citenamefont {Tadano},\ and\ \citenamefont
  {Tanaka}}]{phonopy-phono3py-JPCM}%
  \BibitemOpen
  \bibfield  {author} {\bibinfo {author} {\bibfnamefont {Atsushi}\ \bibnamefont
  {Togo}}, \bibinfo {author} {\bibfnamefont {Laurent}\ \bibnamefont {Chaput}},
  \bibinfo {author} {\bibfnamefont {Terumasa}\ \bibnamefont {Tadano}}, \ and\
  \bibinfo {author} {\bibfnamefont {Isao}\ \bibnamefont {Tanaka}},\ }\bibfield
  {title} {\enquote {\bibinfo {title} {Implementation strategies in phonopy and
  phono3py},}\ }\href {\doibase 10.1088/1361-648X/acd831} {\bibfield  {journal}
  {\bibinfo  {journal} {J. Phys. Condens. Matter}\ }\textbf {\bibinfo {volume}
  {35}},\ \bibinfo {pages} {353001} (\bibinfo {year} {2023})}\BibitemShut
  {NoStop}%
\bibitem [{\citenamefont {Thompson}\ \emph {et~al.}(2022)\citenamefont
  {Thompson} \emph {et~al.}}]{Thompson_2022_CPC}%
  \BibitemOpen
  \bibfield  {author} {\bibinfo {author} {\bibfnamefont {A.~P.}\ \bibnamefont
  {Thompson}} \emph {et~al.},\ }\bibfield  {title} {\enquote {\bibinfo {title}
  {{LAMMPS}--a flexible simulation tool for particle-based materials modeling
  at the atomic, meso, and continuum scales},}\ }\href {\doibase
  10.1016/j.cpc.2021.108171} {\bibfield  {journal} {\bibinfo  {journal}
  {Comput. Phys. Commun.}\ }\textbf {\bibinfo {volume} {271}},\ \bibinfo
  {pages} {108171} (\bibinfo {year} {2022})}\BibitemShut {NoStop}%
\bibitem [{\citenamefont {Novikov}\ \emph {et~al.}(2021)\citenamefont
  {Novikov}, \citenamefont {Gubaev}, \citenamefont {Podryabinkin},\ and\
  \citenamefont {Shapeev}}]{Novikov_2021}%
  \BibitemOpen
  \bibfield  {author} {\bibinfo {author} {\bibfnamefont {Ivan~S}\ \bibnamefont
  {Novikov}}, \bibinfo {author} {\bibfnamefont {Konstantin}\ \bibnamefont
  {Gubaev}}, \bibinfo {author} {\bibfnamefont {Evgeny~V}\ \bibnamefont
  {Podryabinkin}}, \ and\ \bibinfo {author} {\bibfnamefont {Alexander~V}\
  \bibnamefont {Shapeev}},\ }\bibfield  {title} {\enquote {\bibinfo {title}
  {The {{MLIP}} package: moment tensor potentials with {{MPI}} and active
  learning},}\ }\href {\doibase 10.1088/2632-2153/abc9fe} {\bibfield  {journal}
  {\bibinfo  {journal} {Machine Learning: Science and Technology}\ }\textbf
  {\bibinfo {volume} {2}},\ \bibinfo {pages} {025002} (\bibinfo {year}
  {2021})}\BibitemShut {NoStop}%
\bibitem [{\citenamefont {Henkelman}\ \emph {et~al.}(2000)\citenamefont
  {Henkelman}, \citenamefont {Uberuaga},\ and\ \citenamefont
  {J{\'o}nsson}}]{Henkelman_2000_CI}%
  \BibitemOpen
  \bibfield  {author} {\bibinfo {author} {\bibfnamefont {G.}~\bibnamefont
  {Henkelman}}, \bibinfo {author} {\bibfnamefont {B.~P.}\ \bibnamefont
  {Uberuaga}}, \ and\ \bibinfo {author} {\bibfnamefont {H.}~\bibnamefont
  {J{\'o}nsson}},\ }\bibfield  {title} {\enquote {\bibinfo {title} {A climbing
  image nudged elastic band method for finding saddle points and minimum energy
  paths},}\ }\href {\doibase 10.1063/1.1329672} {\bibfield  {journal} {\bibinfo
   {journal} {J. Chem. Phys.}\ }\textbf {\bibinfo {volume} {113}},\ \bibinfo
  {pages} {9901--9904} (\bibinfo {year} {2000})}\BibitemShut {NoStop}%
\bibitem [{\citenamefont {Henkelman}\ and\ \citenamefont
  {J{\'o}nsson}(2000)}]{Henkelman_2000_JCP}%
  \BibitemOpen
  \bibfield  {author} {\bibinfo {author} {\bibfnamefont {G.}~\bibnamefont
  {Henkelman}}\ and\ \bibinfo {author} {\bibfnamefont {H.}~\bibnamefont
  {J{\'o}nsson}},\ }\bibfield  {title} {\enquote {\bibinfo {title} {Improved
  tangent estimate in the nudged elastic band method for finding minimum energy
  paths and saddle points},}\ }\href {\doibase 10.1063/1.1323224} {\bibfield
  {journal} {\bibinfo  {journal} {J. Chem. Phys.}\ }\textbf {\bibinfo {volume}
  {113}},\ \bibinfo {pages} {9978} (\bibinfo {year} {2000})}\BibitemShut
  {NoStop}%
\bibitem [{\citenamefont {Larsen}\ \emph {et~al.}(2017)\citenamefont {Larsen},
  \citenamefont {Mortensen}, \citenamefont {Blomqvist}, \citenamefont
  {Castelli}, \citenamefont {Christensen}, \citenamefont {Du{\l}ak},
  \citenamefont {Friis}, \citenamefont {Groves}, \citenamefont {Hammer},
  \citenamefont {Hargus}, \citenamefont {Hermes}, \citenamefont {Jennings},
  \citenamefont {Jensen}, \citenamefont {Kermode}, \citenamefont {Kitchin},
  \citenamefont {Kolsbjerg}, \citenamefont {Kubal}, \citenamefont {Kaasbjerg},
  \citenamefont {Lysgaard}, \citenamefont {Maronsson}, \citenamefont {Maxson},
  \citenamefont {Olsen}, \citenamefont {Pastewka}, \citenamefont {Peterson},
  \citenamefont {Rostgaard}, \citenamefont {Schi{\o}tz}, \citenamefont
  {Sch\"{u}tt}, \citenamefont {Strange}, \citenamefont {Thygesen},
  \citenamefont {Vegge}, \citenamefont {Vilhelmsen}, \citenamefont {Walter},
  \citenamefont {Zeng},\ and\ \citenamefont {Jacobsen}}]{ase-paper}%
  \BibitemOpen
  \bibfield  {author} {\bibinfo {author} {\bibfnamefont {Ask~Hjorth}\
  \bibnamefont {Larsen}}, \bibinfo {author} {\bibfnamefont {Jens~J{\o}rgen}\
  \bibnamefont {Mortensen}}, \bibinfo {author} {\bibfnamefont {Jakob}\
  \bibnamefont {Blomqvist}}, \bibinfo {author} {\bibfnamefont {Ivano~E}\
  \bibnamefont {Castelli}}, \bibinfo {author} {\bibfnamefont {Rune}\
  \bibnamefont {Christensen}}, \bibinfo {author} {\bibfnamefont {Marcin}\
  \bibnamefont {Du{\l}ak}}, \bibinfo {author} {\bibfnamefont {Jesper}\
  \bibnamefont {Friis}}, \bibinfo {author} {\bibfnamefont {Michael~N}\
  \bibnamefont {Groves}}, \bibinfo {author} {\bibfnamefont {Bj{\o}rk}\
  \bibnamefont {Hammer}}, \bibinfo {author} {\bibfnamefont {Cory}\ \bibnamefont
  {Hargus}}, \bibinfo {author} {\bibfnamefont {Eric~D}\ \bibnamefont {Hermes}},
  \bibinfo {author} {\bibfnamefont {Paul~C}\ \bibnamefont {Jennings}}, \bibinfo
  {author} {\bibfnamefont {Peter~Bjerre}\ \bibnamefont {Jensen}}, \bibinfo
  {author} {\bibfnamefont {James}\ \bibnamefont {Kermode}}, \bibinfo {author}
  {\bibfnamefont {John~R}\ \bibnamefont {Kitchin}}, \bibinfo {author}
  {\bibfnamefont {Esben~Leonhard}\ \bibnamefont {Kolsbjerg}}, \bibinfo {author}
  {\bibfnamefont {Joseph}\ \bibnamefont {Kubal}}, \bibinfo {author}
  {\bibfnamefont {Kristen}\ \bibnamefont {Kaasbjerg}}, \bibinfo {author}
  {\bibfnamefont {Steen}\ \bibnamefont {Lysgaard}}, \bibinfo {author}
  {\bibfnamefont {J\'{o}n~Bergmann}\ \bibnamefont {Maronsson}}, \bibinfo
  {author} {\bibfnamefont {Tristan}\ \bibnamefont {Maxson}}, \bibinfo {author}
  {\bibfnamefont {Thomas}\ \bibnamefont {Olsen}}, \bibinfo {author}
  {\bibfnamefont {Lars}\ \bibnamefont {Pastewka}}, \bibinfo {author}
  {\bibfnamefont {Andrew}\ \bibnamefont {Peterson}}, \bibinfo {author}
  {\bibfnamefont {Carsten}\ \bibnamefont {Rostgaard}}, \bibinfo {author}
  {\bibfnamefont {Jakob}\ \bibnamefont {Schi{\o}tz}}, \bibinfo {author}
  {\bibfnamefont {Ole}\ \bibnamefont {Sch\"{u}tt}}, \bibinfo {author}
  {\bibfnamefont {Mikkel}\ \bibnamefont {Strange}}, \bibinfo {author}
  {\bibfnamefont {Kristian~S}\ \bibnamefont {Thygesen}}, \bibinfo {author}
  {\bibfnamefont {Tejs}\ \bibnamefont {Vegge}}, \bibinfo {author}
  {\bibfnamefont {Lasse}\ \bibnamefont {Vilhelmsen}}, \bibinfo {author}
  {\bibfnamefont {Michael}\ \bibnamefont {Walter}}, \bibinfo {author}
  {\bibfnamefont {Zhenhua}\ \bibnamefont {Zeng}}, \ and\ \bibinfo {author}
  {\bibfnamefont {Karsten~W}\ \bibnamefont {Jacobsen}},\ }\bibfield  {title}
  {\enquote {\bibinfo {title} {The atomic simulation environment---a {Python}
  library for working with atoms},}\ }\href
  {http://stacks.iop.org/0953-8984/29/i=27/a=273002} {\bibfield  {journal}
  {\bibinfo  {journal} {Journal of Physics: Condensed Matter}\ }\textbf
  {\bibinfo {volume} {29}},\ \bibinfo {pages} {273002} (\bibinfo {year}
  {2017})}\BibitemShut {NoStop}%
\bibitem [{\citenamefont {Souza}\ \emph {et~al.}(2002)\citenamefont {Souza},
  \citenamefont {{\'I}\~{n}iguez},\ and\ \citenamefont
  {Vanderbilt}}]{Souza_2002_PRL}%
  \BibitemOpen
  \bibfield  {author} {\bibinfo {author} {\bibfnamefont {I.}~\bibnamefont
  {Souza}}, \bibinfo {author} {\bibfnamefont {J.}~\bibnamefont
  {{\'I}\~{n}iguez}}, \ and\ \bibinfo {author} {\bibfnamefont {D.}~\bibnamefont
  {Vanderbilt}},\ }\bibfield  {title} {\enquote {\bibinfo {title}
  {First-principles approach to insulators in finite electric fields},}\ }\href
  {\doibase 10.1103/PhysRevLett.89.117602} {\bibfield  {journal} {\bibinfo
  {journal} {Phys. Rev. Lett.}\ }\textbf {\bibinfo {volume} {89}},\ \bibinfo
  {pages} {117602} (\bibinfo {year} {2002})}\BibitemShut {NoStop}%
\bibitem [{\citenamefont {Umari}\ and\ \citenamefont
  {Pasquarello}(2002)}]{PhysRevLett.89.157602}%
  \BibitemOpen
  \bibfield  {author} {\bibinfo {author} {\bibfnamefont {P.}~\bibnamefont
  {Umari}}\ and\ \bibinfo {author} {\bibfnamefont {Alfredo}\ \bibnamefont
  {Pasquarello}},\ }\bibfield  {title} {\enquote {\bibinfo {title} {Ab initio
  molecular dynamics in a finite homogeneous electric field},}\ }\href
  {\doibase 10.1103/PhysRevLett.89.157602} {\bibfield  {journal} {\bibinfo
  {journal} {Phys. Rev. Lett.}\ }\textbf {\bibinfo {volume} {89}},\ \bibinfo
  {pages} {157602} (\bibinfo {year} {2002})}\BibitemShut {NoStop}%
\bibitem [{\citenamefont {Liu}\ \emph {et~al.}(2027)\citenamefont {Liu},
  \citenamefont {Marsman}, \citenamefont {Kresse},\ and\ \citenamefont
  {Franchini}}]{LIU2027115271}%
  \BibitemOpen
  \bibfield  {author} {\bibinfo {author} {\bibfnamefont {Peitao}\ \bibnamefont
  {Liu}}, \bibinfo {author} {\bibfnamefont {Martijn}\ \bibnamefont {Marsman}},
  \bibinfo {author} {\bibfnamefont {Georg}\ \bibnamefont {Kresse}}, \ and\
  \bibinfo {author} {\bibfnamefont {Cesare}\ \bibnamefont {Franchini}},\
  }\bibfield  {title} {\enquote {\bibinfo {title} {Assessment of
  electric-field-induced forces for bulk solids within the projector-augmented
  wave method},}\ }\href {\doibase 10.1016/j.commatsci.2026.115271} {\bibfield
  {journal} {\bibinfo  {journal} {Computational Materials Science}\ }\textbf
  {\bibinfo {volume} {277}},\ \bibinfo {pages} {115271} (\bibinfo {year}
  {2027})}\BibitemShut {NoStop}%
\bibitem [{\citenamefont {Sipe}\ and\ \citenamefont
  {Shkrebtii}(2000)}]{Sipe_2000_PRB}%
  \BibitemOpen
  \bibfield  {author} {\bibinfo {author} {\bibfnamefont {J.~E.}\ \bibnamefont
  {Sipe}}\ and\ \bibinfo {author} {\bibfnamefont {A.~I.}\ \bibnamefont
  {Shkrebtii}},\ }\bibfield  {title} {\enquote {\bibinfo {title} {Second-order
  optical response in semiconductors},}\ }\href {\doibase
  10.1103/PhysRevB.61.5337} {\bibfield  {journal} {\bibinfo  {journal} {Phys.
  Rev. B}\ }\textbf {\bibinfo {volume} {61}},\ \bibinfo {pages} {5337}
  (\bibinfo {year} {2000})}\BibitemShut {NoStop}%
\bibitem [{\citenamefont {Young}\ and\ \citenamefont
  {Rappe}(2012)}]{Young_2012_PRL}%
  \BibitemOpen
  \bibfield  {author} {\bibinfo {author} {\bibfnamefont {S.~M.}\ \bibnamefont
  {Young}}\ and\ \bibinfo {author} {\bibfnamefont {A.~M.}\ \bibnamefont
  {Rappe}},\ }\bibfield  {title} {\enquote {\bibinfo {title} {First principles
  calculation of the shift current photovoltaic effect in ferroelectrics},}\
  }\href {\doibase 10.1103/PhysRevLett.109.116601} {\bibfield  {journal}
  {\bibinfo  {journal} {Phys. Rev. Lett.}\ }\textbf {\bibinfo {volume} {109}},\
  \bibinfo {pages} {116601} (\bibinfo {year} {2012})}\BibitemShut {NoStop}%
\bibitem [{\citenamefont {Mostofi}\ \emph {et~al.}(2014)\citenamefont
  {Mostofi}, \citenamefont {Yates}, \citenamefont {Pizzi}, \citenamefont {Lee},
  \citenamefont {Souza}, \citenamefont {Vanderbilt},\ and\ \citenamefont
  {Marzari}}]{Mostofi_2014_CPC}%
  \BibitemOpen
  \bibfield  {author} {\bibinfo {author} {\bibfnamefont {A.~A.}\ \bibnamefont
  {Mostofi}}, \bibinfo {author} {\bibfnamefont {J.~R.}\ \bibnamefont {Yates}},
  \bibinfo {author} {\bibfnamefont {G.}~\bibnamefont {Pizzi}}, \bibinfo
  {author} {\bibfnamefont {Y.-S.}\ \bibnamefont {Lee}}, \bibinfo {author}
  {\bibfnamefont {I.}~\bibnamefont {Souza}}, \bibinfo {author} {\bibfnamefont
  {D.}~\bibnamefont {Vanderbilt}}, \ and\ \bibinfo {author} {\bibfnamefont
  {N.}~\bibnamefont {Marzari}},\ }\bibfield  {title} {\enquote {\bibinfo
  {title} {An updated version of {Wannier90}: A tool for obtaining
  maximally-localized {{Wannier}} functions},}\ }\href {\doibase
  10.1016/j.cpc.2014.05.003} {\bibfield  {journal} {\bibinfo  {journal}
  {Comput. Phys. Commun.}\ }\textbf {\bibinfo {volume} {185}},\ \bibinfo
  {pages} {2309} (\bibinfo {year} {2014})}\BibitemShut {NoStop}%
\bibitem [{\citenamefont {Iba{\~n}ez-Azpiroz}\ \emph
  {et~al.}(2018)\citenamefont {Iba{\~n}ez-Azpiroz}, \citenamefont {Tsirkin},\
  and\ \citenamefont {Souza}}]{IbanezAzpiroz_2018_PRB}%
  \BibitemOpen
  \bibfield  {author} {\bibinfo {author} {\bibfnamefont {Julen}\ \bibnamefont
  {Iba{\~n}ez-Azpiroz}}, \bibinfo {author} {\bibfnamefont {Stepan~S.}\
  \bibnamefont {Tsirkin}}, \ and\ \bibinfo {author} {\bibfnamefont {Ivo}\
  \bibnamefont {Souza}},\ }\bibfield  {title} {\enquote {\bibinfo {title} {Ab
  initio calculation of the shift photocurrent by {Wannier} interpolation},}\
  }\href {\doibase 10.1103/PhysRevB.97.245143} {\bibfield  {journal} {\bibinfo
  {journal} {Phys. Rev. B}\ }\textbf {\bibinfo {volume} {97}},\ \bibinfo
  {pages} {245143} (\bibinfo {year} {2018})}\BibitemShut {NoStop}%
\end{thebibliography}%

\end{document}


\renewcommand{\thefigure}{S\arabic{figure}}
\renewcommand{\thetable}{S\arabic{table}}
\renewcommand{\theequation}{S\arabic{equation}}
\title{Supplemental Material to \\
Competing Pathways for Electric-Field-Driven Chirality Switching in NbOCl$_2$ \\
at Finite Temperature}
\author{Zhengyu Tu}
\affiliation{College of Materials Science and Engineering, Hunan University, Changsha 410082, China }
\affiliation{Shenyang National Laboratory for Materials Science, Institute of Metal Research, Chinese Academy of Sciences, Shenyang 110016, China}

\author{Jiantao Wang}
\affiliation{Shenyang National Laboratory for Materials Science, Institute of Metal Research, Chinese Academy of Sciences, Shenyang 110016, China}

\author{Hao Wang}
\affiliation{Shenyang National Laboratory for Materials Science, Institute of Metal Research, Chinese Academy of Sciences, Shenyang 110016, China}
\affiliation{School of Materials Science and Engineering, University of Science and Technology of China, Shenyang 110016, China}

\author{Pengfei Guan}
\affiliation{Ningbo Institute of Materials Technology and Engineering, Chinese Academy of Sciences, Ningbo, Zhejiang 315201, China}

\author{Yan Sun}
\affiliation{Shenyang National Laboratory for Materials Science, Institute of Metal Research, Chinese Academy of Sciences, Shenyang 110016, China}
\affiliation{School of Materials Science and Engineering, University of Science and Technology of China, Shenyang 110016, China}

\author{Xing-Qiu Chen}
\email{xingqiu.chen@imr.ac.cn}
\affiliation{Shenyang National Laboratory for Materials Science, Institute of Metal Research, Chinese Academy of Sciences, Shenyang 110016, China}
\affiliation{School of Materials Science and Engineering, University of Science and Technology of China, Shenyang 110016, China}

\author{Peitao Liu}
\email{ptliu@imr.ac.cn}
\affiliation{Shenyang National Laboratory for Materials Science, Institute of Metal Research, Chinese Academy of Sciences, Shenyang 110016, China}
\affiliation{School of Materials Science and Engineering, University of Science and Technology of China, Shenyang 110016, China}
\maketitle

\smsec{1}{Crystal structures}

\noindent\begin{minipage}{\linewidth}
\makeatletter\def\@captype{table}\makeatother
\small
\setlength{\abovecaptionskip}{0pt}
\caption{DFT-optimized lattice parameters and fractional coordinates
of symmetry-inequivalent atoms in the conventional unit cells
of the two \cphase{} enantiomers and the achiral \cpara{}
structure of \nb{} shown in Fig.~\ref*{fig:1}(a) of the main text.}\label{sm:structures}
\centering
\normalsize
\begin{ruledtabular}
\begin{tabular}{ccccc}
\multicolumn{5}{c}{\textbf{\cphase{}-left (No.~5)}}\\
\hline
\multicolumn{2}{c}{\makebox[0pt]{$\beta=105.489^\circ$}} & $a=13.1266$~\AA & $b=3.8833$~\AA & $c=6.7041$~\AA\\
\hline
Atom & Wyckoff position & $x$ & $y$ & $z$\\
\hline
Nb & $4c$ & $0.000149$ & $-0.029022$ & $0.278925$\\
O & $4c$ & $0.499037$ & $\phantom{-}0.003695$ & $0.728166$\\
Cl(1) & $4c$ & $0.133830$ & $\phantom{-}0.015710$ & $0.069133$\\
Cl(2) & $4c$ & $0.153271$ & $\phantom{-}0.009616$ & $0.581097$\\
\end{tabular}
\end{ruledtabular}
\par\bigskip
\begin{ruledtabular}
\begin{tabular}{ccccc}
\multicolumn{5}{c}{\textbf{\cpara{} (No.~12)}}\\
\hline
\multicolumn{2}{c}{\makebox[0pt]{$\beta=105.451^\circ$}} & $a=13.1844$~\AA & $b=3.8385$~\AA & $c=6.7121$~\AA\\
\hline
Atom & Wyckoff position & $x$ & $y$ & $z$\\
\hline
Nb & $4i$ & $0.000050$ & $0$ & $0.279171$\\
O & $4i$ & $0.498925$ & $0$ & $0.729955$\\
Cl(1) & $4i$ & $0.133848$ & $0$ & $0.069108$\\
Cl(2) & $4i$ & $0.152950$ & $0$ & $0.580925$\\
\end{tabular}
\end{ruledtabular}
\par\bigskip
\begin{ruledtabular}
\begin{tabular}{ccccc}
\multicolumn{5}{c}{\textbf{\cphase{}-right (No.~5)}}\\
\hline
\multicolumn{2}{c}{\makebox[0pt]{$\beta=105.489^\circ$}} & $a=13.1266$~\AA & $b=3.8833$~\AA & $c=6.7041$~\AA\\
\hline
Atom & Wyckoff position & $x$ & $y$ & $z$\\
\hline
Nb & $4c$ & $0.000149$ & $\phantom{-}0.029022$ & $0.278925$\\
O & $4c$ & $0.499037$ & $-0.003695$ & $0.728166$\\
Cl(1) & $4c$ & $0.133830$ & $-0.015710$ & $0.069133$\\
Cl(2) & $4c$ & $0.153271$ & $-0.009616$ & $0.581097$\\
\end{tabular}
\end{ruledtabular}
\end{minipage}

\clearpage
\smsec{2}{Machine-learning potential and electric field}
\smsub{2.1}{Reference configurations and training/test errors}

A single zero-field moment tensor potential (MTP)~\cite{Shapeev_2016_MMS,PhysRevLett.134.178001,PhysRevMaterials.9.053805} underlies the finite-temperature trajectories and reversal paths in Figs.~\ref*{fig:2} and~\ref*{fig:3} of the main text.
The reference dataset was constructed through multiple active-learning cycles starting from the $C2$, $C2/m$, and $Immm$ phases of NbOCl$_2$.
An initial set of 1003 configurations was generated by on-the-fly molecular dynamics (MD) simulations in VASP~\cite{PhysRevB.100.014105,PhysRevMaterials.5.053804} over a temperature range of 100--700~K, using Bayesian force-error estimates for configuration selection.
The dataset was subsequently expanded through $NVT$ and $NPT$ simulations at 300--600~K, with isotropic linear strains ranging from $-5\%$ to $+5\%$ and external pressures up to 50~GPa.
Committees of moment tensor potentials were used for configurational sampling.
Candidate configurations were ranked according to the maximum per-atom force disagreement among committee members and further selected based on structural diversity.
The final dataset comprises 3688 configurations of 96 atoms each.
The selected configurations were labeled using density functional theory (DFT) single-point calculations.
The configurations were randomly divided into training and test sets in a 9:1 ratio.

The reference energies, atomic forces, and stresses were calculated using the Vienna Ab initio Simulation Package (VASP)~\cite{Kresse_1996_PRB}.
We used the projector augmented-wave (PAW) method and the Perdew--Burke--Ernzerhof (PBE) exchange-correlation functional~\cite{Perdew_1996_PRL}.
Grimme's D2 dispersion correction~\cite{Grimme_2006_JCC} was included to account for van der Waals interactions.
The plane-wave energy cutoff was set to 520~eV, and $\Gamma$-centered $k$-point meshes were generated with a spacing parameter of 0.1885~\AA$^{-1}$.

\begin{figure}[!ht]
\centering
\includegraphics[width=0.73\linewidth]{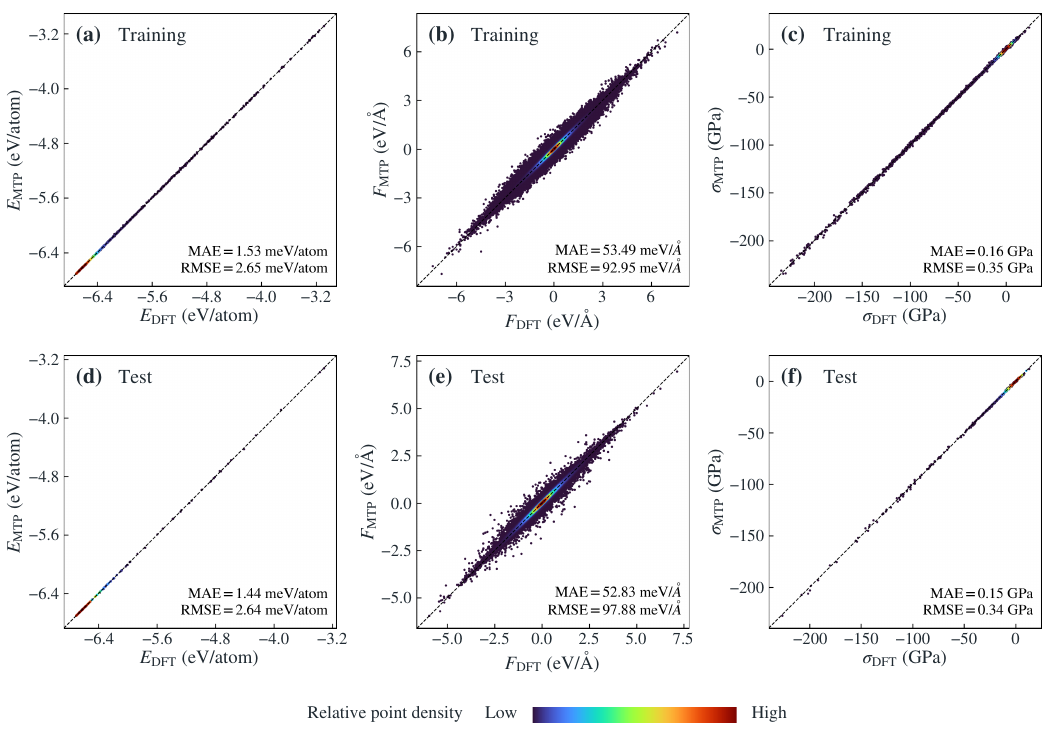}
\caption{Comparison of MTP predictions with DFT reference energies
per atom, atomic force components, and stress components
for (a--c) training and (d--f) test configurations. Color indicates relative point density.
Each panel gives the mean absolute error (MAE) and root-mean-square error (RMSE).}\label{sm:parity}
\end{figure}

The MTP described the local atomic environment within a cutoff radius of 6.0~\AA.
For each ordered pair of atomic species, six radial functions were expanded in a basis of eight Chebyshev polynomials over the interval from 1.2 to 6.0~\AA.
The atomic energy was expressed as a species-dependent constant plus a linear combination of 5323 scalar invariants constructed from moment tensors of ranks 0--3.
The basis included interactions up to six-body order.
The resulting model contained 5758 coefficients, comprising 432 radial expansion coefficients, 5323 linear coefficients, and three species-dependent energy offsets.
Figure~\ref{sm:parity} compares the MTP predictions with the DFT reference energies, atomic forces, and stresses
for the training and test sets. The test-set root-mean-square errors are 2.64~meV/atom for energies, 97.88~meV/\AA{} for forces, and 0.34~GPa for stresses.

\begin{figure}[!ht]
\centering
\includegraphics[width=0.50\linewidth]{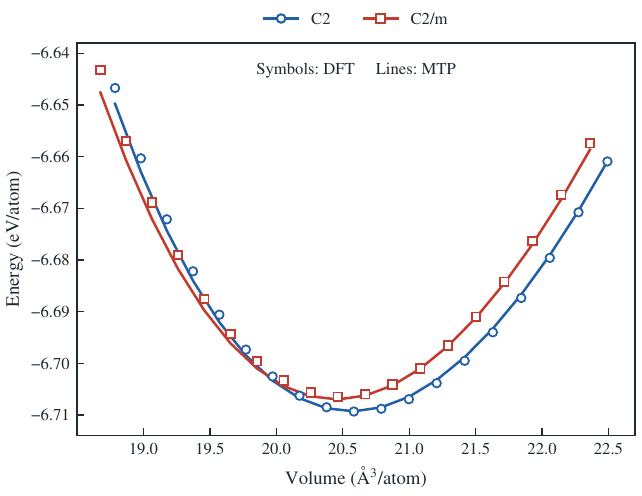}
\caption{Energy per atom versus volume per atom under uniform scaling of \cphase{} and \cpara. Open symbols show DFT energies. Lines join MTP energies evaluated at the same geometries.}\label{sm:eos}
\end{figure}

\clearpage
\smsub{2.2}{Response to uniform strain and local displacements}
\noindent\textit{Uniform strain.}---Figure~\ref{sm:eos} compares the energy--volume curves of the \cphase{} and \cpara{} phases obtained using DFT and the MTP.
The lattice vectors were uniformly scaled by factors ranging from 0.97 to 1.03 at 19 sampling points.

\begin{figure}[!ht]
\centering
\includegraphics[width=0.92\linewidth]{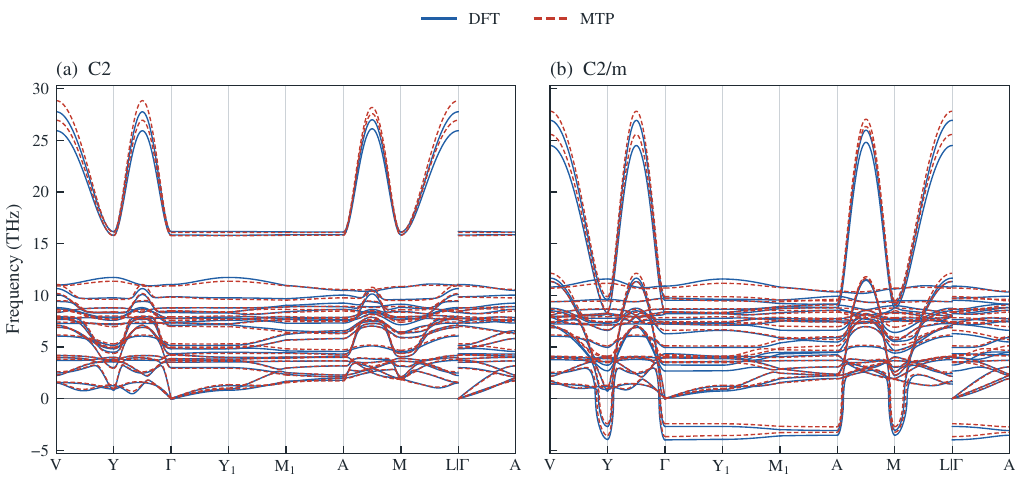}
\caption{Harmonic phonon dispersions of (a) \cphase{} and (b) \cpara. Solid and dashed lines show DFT and MTP frequencies, respectively. Negative values denote imaginary frequencies.}\label{sm:phonons}
\end{figure}

\noindent\textit{Local displacements.}---Figure~\ref{sm:phonons} compares the phonon dispersions of the \cphase{} and \cpara{} phases calculated using DFT and the MTP.
Harmonic force constants were obtained using the finite-displacement method implemented in Phonopy~\cite{phonopy-phono3py-JPCM},
with $2\times2\times2$ supercells and an atomic displacement amplitude of 0.01~\AA.
The MTP reproduces the main features of the DFT phonon dispersions, including the pronounced imaginary modes in the \cpara{} phase.

\smsub{2.3}{Electric enthalpy and atomic forces}

In both the MD simulations and NEB calculations, the electric field was applied along the crystallographic $b$ axis,
which coincides with the Cartesian $y$ direction ($E_b=E_y$).
To first order in the field, the electric enthalpy is
\begin{subequations}\label{sm:field}
\begin{equation}
\mathcal H_E=U_{\mathrm{MTP}}-E_y\Delta M_y,\qquad
\Delta M_y=\sum_i q_i(y_i-y_{i,\mathrm{ref}}).
\label{sm:enthalpy}
\end{equation}
Here, $U_{\mathrm{MTP}}$ is the zero-field potential energy and $\Delta M_y$ is the change in the $y$ component of the dipole moment.
For atom $i$, $q_i$ is the fixed Born effective charge and $y_i-y_{i,\mathrm{ref}}$ is the displacement along $y$ from the reference configuration, evaluated using unwrapped coordinates.
At fixed field, the force on atom $i$ is
\begin{equation}
\mathbf F_i=-\nabla_{\mathbf r_i}\mathcal H_E
=\mathbf F_i^{\mathrm{MTP}}+q_i\mathbf E,
\qquad \mathbf F_i^{\mathrm{MTP}}=-\nabla_{\mathbf r_i}U_{\mathrm{MTP}}.
\label{sm:force}
\end{equation}
\end{subequations}
Here, $\mathbf F_i^{\mathrm{MTP}}$ is the zero-field MTP force evaluated at the same atomic positions.
This approximation retains the longitudinal coupling to the applied field using configuration-independent effective charges.

The longitudinal components of the Born effective charge tensors, $Z^{*}_{i,yy}$, were calculated using density functional perturbation theory for nine configurations
along the zero-field homogeneous reversal pathway.
The effective charges were averaged over all configurations and equivalent atomic sites.
The two inequivalent Cl groups were assigned their mean effective charge.
The resulting charge-neutral set of effective charges was $+9.3866e$, $-8.3335e$, and $-0.52655e$ for Nb, O, and Cl, respectively.

\begin{figure}[!ht]
\centering
\includegraphics[width=0.94\linewidth]{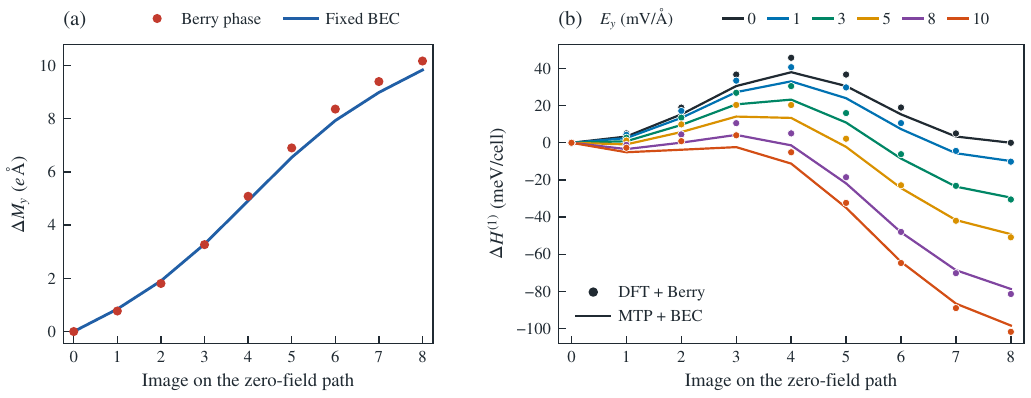}
\caption{(a) Dipole changes along the homogeneous reversal path calculated using the Berry-phase approach and fixed Born effective charges (BECs). (b) First-order electric enthalpy profiles evaluated along the same zero-field homogeneous reversal pathway using DFT energies and Berry-phase dipoles or MTP energies and fixed BECs. All energies are referenced to the initial configuration.}\label{sm:dipole}
\end{figure}

To assess the accuracy of the fixed-charge approximation, we compared the dipole changes calculated using the effective charges
with those obtained from the Berry-phase approach along the same reversal path.
The DFPT calculations of the Born effective charges and the Berry-phase calculations employed a $\Gamma$-centered $3\times9\times6$ $k$-point mesh
and an electronic convergence threshold of $10^{-8}$~eV.
As shown in Fig.~\ref{sm:dipole}(a), the magnitude of the dipole change between the two enantiomers is 9.83~$e$\,\AA{} per 16-atom conventional
cell in the fixed-charge model, in good agreement with the Berry-phase result of 10.17~$e$\,\AA{} per cell.

Figure~\ref{sm:dipole}(b) compares the electric enthalpy profiles at different electric field strengths.
The reference profiles were obtained by combining DFT energies with Berry-phase dipoles, whereas the MTP profiles were calculated using Eq.~\eqref{sm:enthalpy}.
Both sets of profiles were evaluated on the same zero-field pathway without reoptimizing the atomic configurations at finite fields.

\clearpage
\smsec{3}{Finite-temperature molecular dynamics and structural reversal}
\smsub{3.1}{Simulation protocol}

All production MD simulations reported in Fig.~\ref*{fig:2} of the main text were performed using LAMMPS~\cite{Thompson_2022_CPC,Novikov_2021} with a time step of 1~fs.
The periodic supercell contained 96,000 atoms distributed over 20 layers, with 40 parallel Nb--O chains per layer and 30 Nb sites per chain.
The simulations were conducted at temperatures of 100, 150, and 200~K under electric fields of 0, 1, 3, 5, 8, and 10~\mv.
One production trajectory was generated for each temperature--field combination.
All simulations started from the same \cphase{} enantiomer.

At each temperature, the system was first equilibrated at zero field and zero external stress for 100~ps in the $NPT$ ensemble, allowing both the cell shape and volume to fluctuate.
The cell shape and volume were then fixed, and the system was equilibrated for another 20~ps in the $NVT$ ensemble at zero field.
At $t=0$, the electric field was set to its target value, and the $NVT$ simulation was continued for 3~ns using the forces given by Eq.~\eqref{sm:force}.
The zero-field trajectory at 200~K was extended to 5~ns for the spatial analyses in Fig.~\ref*{fig:2}(e) and (f) of the main text.
All comparisons of reversal times were restricted to the first 3~ns.
We determined $t_{80}$ as the first saved time at which $f(t)\geq0.8$.
Trajectories that did not reach this threshold within 3~ns were omitted from Fig.~\ref*{fig:2}(d).
The Nos\'e--Hoover thermostat and barostat were employed with damping times of 0.1 and 1~ps, respectively.

\smsub{3.2}{Fractions of reversed sites and chains}

For each Nb site $i$, we tracked the two O neighbors that form the long and short Nb--O bonds in the reference structure throughout the MD simulations.
We calculated $s_i(t)$ from the instantaneous bond lengths using Eq.~(\ref*{eq:local-order}) of the main text and classified the site as reversed if $s_i(t)<-0.5$.
The fraction of reversed sites is the integral of the normalized distribution of $s_i(t)$ below this threshold:
\begin{equation}
 f(t)=\frac{1}{N_{\mathrm{Nb}}}\sum_{i=1}^{N_{\mathrm{Nb}}}
 \int_{s<-0.5}\delta\!\left(s-s_i(t)\right)\,\mathrm{d}s,
 \label{sm:fraction}
\end{equation}
where $\delta$ is the Dirac delta function and $N_{\mathrm{Nb}}=24,000$ is the total number of Nb sites.

The order parameter of each Nb--O chain was calculated by averaging the local order parameters over the 30 Nb sites along the chain.
A chain was classified as reversed when its average order parameter was negative.
The fraction of reversed chains was calculated as
\begin{equation}
 \bar{s}_j(t)=\frac{1}{30}\sum_{i\in j}s_i(t),\qquad
 q(t)=\frac{1}{N_{\mathrm{ch}}}\sum_{j=1}^{N_{\mathrm{ch}}}
 \int_{s<0}\delta\!\left(s-\bar{s}_j(t)\right)\,\mathrm{d}s,
 \label{sm:chains}
\end{equation}
where $N_{\mathrm{ch}}=800$ is the total number of Nb--O chains.

Within each layer, a contiguous reversed region was defined as a consecutive sequence of reversed chains along $c$,
with periodic boundary conditions taken into account.

\clearpage
\subsection*{S3.3. Random reference for in-layer continuity}

For the random reference in Fig.~\ref*{fig:2}(f) of the main text, we fixed the total number of reversed chains, $K=qN_{\mathrm{ch}}$, but not the number in each layer.
Every subset of $K$ chains among the $N_{\mathrm{ch}}=800$ chains was equally likely.
The probability that a given pair has opposite orientations is therefore $2(K/N_{\mathrm{ch}})(N_{\mathrm{ch}}-K)/(N_{\mathrm{ch}}-1)$.
Summing over the $N_{\mathrm{ch}}$ nearest-neighbor pairs along $c$, including those across the periodic boundaries, gives
\begin{equation}
 \langle B_c\rangle_{\mathrm{rand}}=\frac{2K(N_{\mathrm{ch}}-K)}{N_{\mathrm{ch}}-1}.
 \label{sm:random-mean}
\end{equation}

We generated 50,000 random permutations of the chain positions and assigned the reversed orientation to the first $K$ positions in each permutation.
In Fig.~\ref*{fig:2}(f) of the main text, the dashed line marks the random mean $\langle C_c\rangle_{\mathrm{rand}}=0$, and the gray band spans the 2.5th to 97.5th percentiles of $C_c$ at each $q$.
This band describes the spread among random configurations, not the uncertainty in the MD curves.

\begin{figure}[!ht]
\centering
\includegraphics[width=0.98\linewidth]{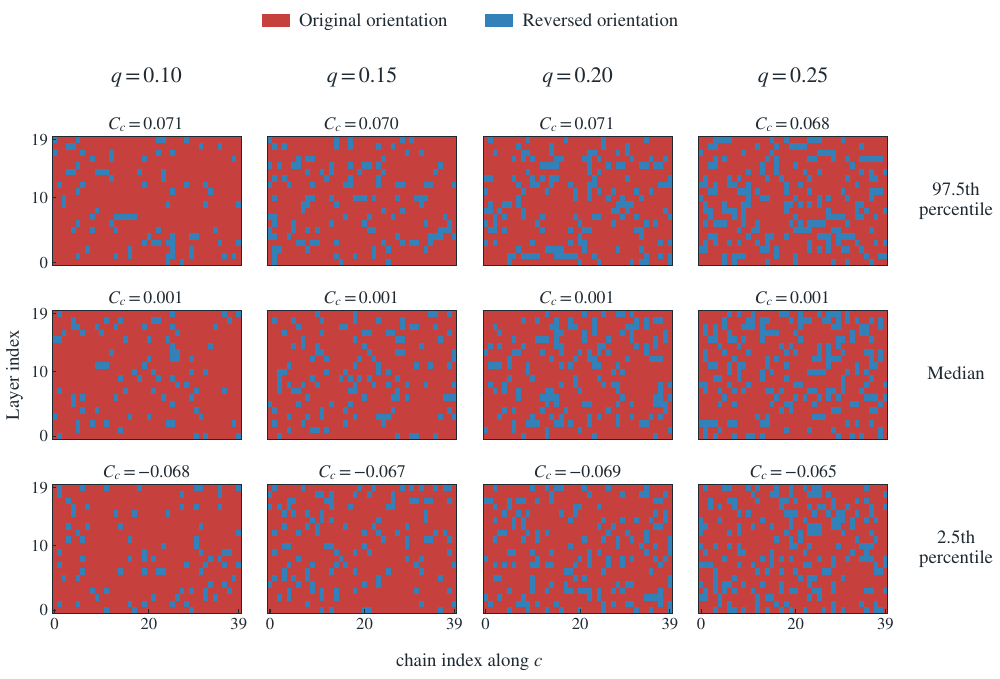}
\caption{Random configurations at the four target fractions in Fig.~\ref*{fig:2}(e) of the main text.
Each pixel represents one chain in its original (red) or reversed (blue) orientation.
For each $q$, the top and bottom rows show individual configurations at the upper and lower limits of the central 95\% range of $C_c$ in Fig.~\ref*{fig:2}(f). The middle row shows configurations at the median.}\label{sm:random-maps}
\end{figure}

Figure~\ref{sm:random-maps} illustrates how the spatial patterns vary across this range.
Short runs of reversed chains occur by chance, but even at the upper edge of the band, $C_c$ is only about 0.07 at all four fractions.
By comparison, $C_c$ exceeds 0.60 in all eight MD snapshots in Fig.~\ref*{fig:2}(e) of the main text.

For each trajectory in Fig.~\ref*{fig:2}(f) of the main text, we grouped frames by $q$ into bins $[q_0-\Delta q/2,q_0+\Delta q/2)$ with $\Delta q=0.025$ and $q_0=0.050,0.075,\ldots,0.275$.
We averaged $q$ and $C_c$ over all frames in each bin.
The solid lines in Fig.~\ref*{fig:2}(f) of the main text connect these bin averages, while the symbols denote the individual snapshots shown in Fig.~\ref*{fig:2}(e) of the main text.

\clearpage
\subsection*{S3.4. Intrachain reversal in molecular dynamics simulations}
\begin{figure}[!ht]
\centering
\includegraphics[width=0.94\linewidth]{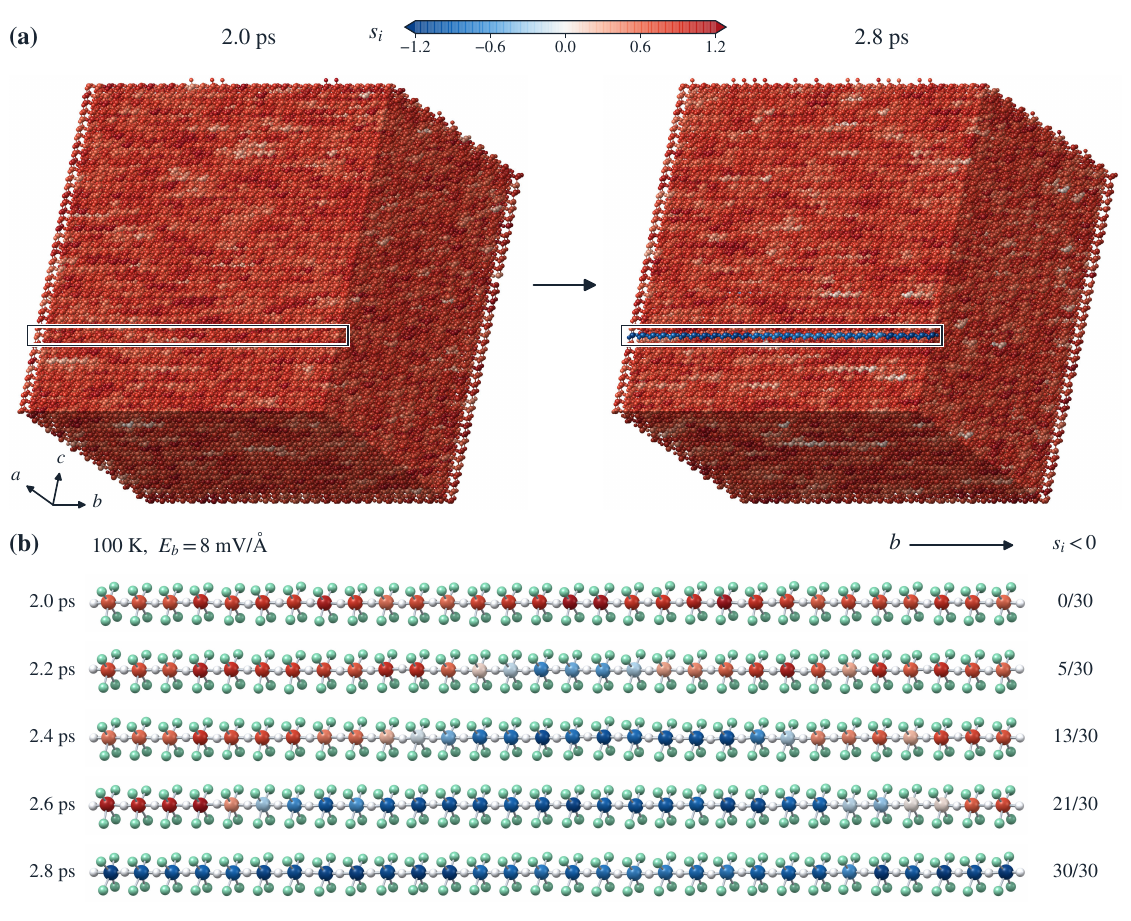}
\caption{Intrachain reversal at 100~K and 8~\mv. (a) Snapshots of the supercell at 2.0 and 2.8~ps. The boxes indicate the selected Nb--O chain. (b) Time evolution of the selected chain at 0.2~ps intervals. The colors of the Nb atoms represent the local order parameter $s_i$, while O and Cl atoms are shown in gray and green, respectively. The numbers on the right indicate the fraction of sites with $s_i<0$.}\label{sm:cold}
\end{figure}

\begin{figure}[!ht]
\centering
\includegraphics[width=0.93\linewidth]{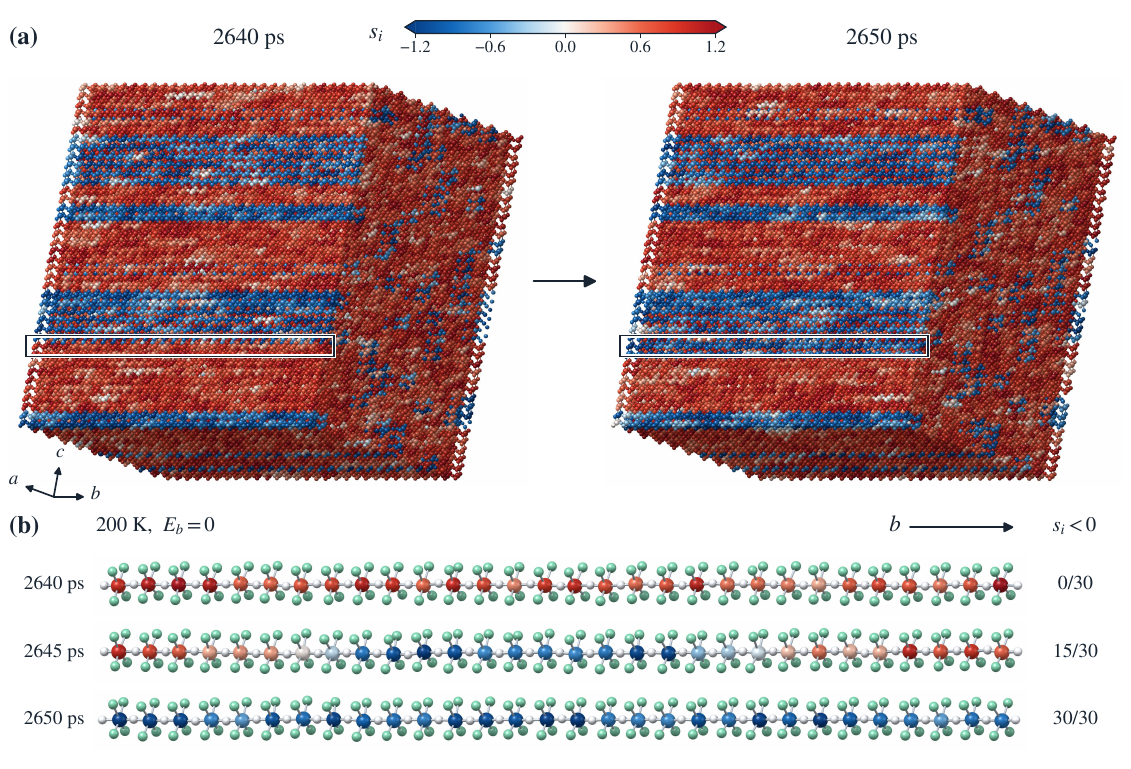}
\caption{Intrachain reversal at 200~K in zero field. (a) Snapshots of the supercell at 2640 and 2650~ps. (b) Time evolution of the selected Nb--O chain at 5~ps intervals. The color scheme and notation are the same as in Fig.~\ref{sm:cold}.}\label{sm:hot}
\end{figure}

Figures~\ref{sm:cold} and~\ref{sm:hot} resolve the nucleation and growth of reversed segments within individual Nb--O chains under two representative conditions.
Here, we use $s_i<0$ to identify the interchange of the long and short Nb--O bonds and resolve the growth of partially reversed segments.
The more restrictive criterion $s_i<-0.5$ used to calculate $f(t)$ in Fig.~\ref*{fig:2}(a)--(d) of the main text reduces the contribution of thermal fluctuations near the symmetric configuration.

At 100~K and 8~\mv{}, a reversed segment comprising five consecutive Nb sites appears at 2.2~ps.
The segment subsequently expands in both directions along the $b$ axis, encompassing 13 and 21 sites at 2.4 and 2.6~ps, respectively.
By 2.8~ps, all 30 Nb sites exhibit reversed bond ordering [Fig.~\ref{sm:cold}(b)].

\clearpage
\noindent At 200~K in the absence of an external electric field, a partially reversed chain is also observed.
The number of reversed sites increases from 0 at 2640~ps to 15 at 2645~ps and finally to 30 at 2650~ps [Fig.~\ref{sm:hot}(b)].
The 15 reversed sites in the intermediate configuration form a contiguous segment along the chain.

\smsec{4}{Reversal pathways and finite-size effects}
\smsub{4.1}{Path optimization}
We determined the reversal pathways using the climbing-image nudged elastic band (CI-NEB) method~\cite{Henkelman_2000_CI}
with a spring constant of 5~eV/\AA$^2$ and a maximum atomic NEB force tolerance of 0.01~eV/\AA.
Each chain-reversal step was optimized separately between two intermediate configurations differing in the orientation of a single chain.
The resulting energy profiles were concatenated to construct the complete reversal pathways shown in Fig.~\ref*{fig:3} of the main text.
For each reversal step, the reaction coordinate was defined as the cumulative path length in atomic configuration space, normalized to the interval $[0,1]$.
The normalized coordinates of successive steps were offset by consecutive integers.
For the DFT calculations, we used the VTST implementation of Quick-Min in VASP with the electronic settings described in Sec.~S2.1.
For the MTP calculations, we held the lattice vectors fixed and used Quick-Min with the improved tangent method~\cite{Henkelman_2000_JCP} in the Atomic Simulation Environment (ASE)~\cite{ase-paper}.
We also required the maximum unprojected atomic force on the climbing image to be at most 0.01~eV/\AA.

\clearpage
\smsub{4.2}{Chain reversal sequences and energy barriers}

The three reversal pathways shown in Fig.~\ref*{fig:3}(a) of the main text were constructed using a periodic monolayer supercell containing six Nb--O chains, each consisting of 30 Nb sites (180 formula units in total).
The chains were numbered sequentially along the $c$ axis.
For visualization, the chains are displayed in the order $4,5,6,1,2,3$, such that the first reversed chain lies near the center of the supercell.
The left and right edges are connected through periodic boundary conditions.
Each unit interval of the reaction coordinate corresponds to the reversal of one chain.
The prescribed reversal sequences and corresponding energy barriers are summarized in Table~\ref{sm:seq}.

\begin{table}[!ht]
\caption{Chain reversal sequences and energy barriers for the three pathways shown in Fig.~\ref*{fig:3}(a) of the main text. Energies are given in \fu}\label{sm:seq}
\begin{ruledtabular}
\begin{tabular}{lccc}
Pathway & Reversal sequence & Second-step barrier & Maximum relative energy\\
\hline
Contiguous growth & $1\to 2\to 3\to 4\to 5\to 6$ & 1.69 & 2.96\\
Two-domain growth & $1\to 4\to 2\to 5\to 3\to 6$ & 1.91 & 4.12\\
Dispersed reversal & $1\to 3\to 5\to 2\to 4\to 6$ & 2.82 & 6.28\\
\end{tabular}
\end{ruledtabular}
\end{table}

The energy barrier for each reversal step was calculated relative to the initial configuration of that step, whereas the maximum energy along the entire pathway was referenced to the initial enantiomer.
For the finite-field calculations shown in Fig.~\ref*{fig:3}(b) of the main text, the contiguous reversal pathway was independently optimized at each field strength using the electric enthalpy and atomic forces given by Eqs.~\eqref{sm:enthalpy} and \eqref{sm:force}, respectively.

For the intermediate configurations in Fig.~\ref*{fig:3}(c) of the main text,
we identified reversed Nb sites using $s_i<0$, consistent with the bond-order criterion used in Figs.~\ref{sm:cold} and~\ref{sm:hot}.

\begin{figure}[!ht]
\centering
\includegraphics[width=0.97\linewidth]{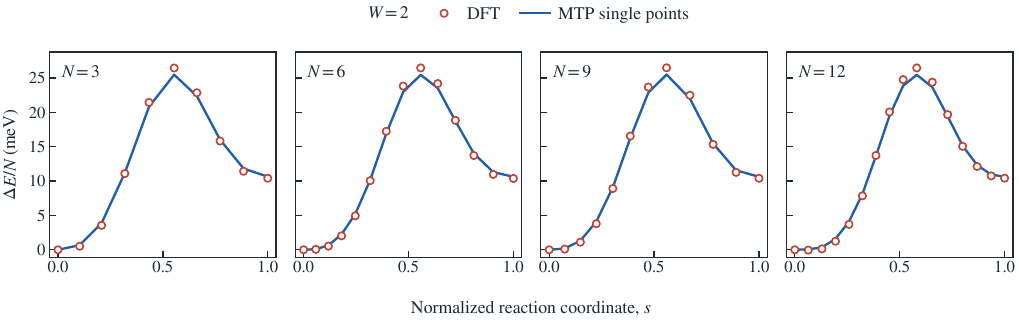}
\caption{Single-chain reversal energy profiles for $N=3$, 6, 9, and 12 at a fixed number of chains per layer ($W$=2). Open circles show DFT energies, and solid lines connect MTP single-point energies along the same DFT-optimized paths. $\Delta E$ is the average energy change per layer relative to the initial state, and $N$ is the number of Nb--O units per chain.}\label{sm:paths}
\end{figure}

\smsub{4.3}{MTP energies on DFT-optimized reversal paths}
To assess the accuracy of the MTP for single-chain reversal, we evaluated MTP single-point energies along DFT-optimized CI-NEB pathways for $N=3$, 6, 9, and 12 Nb sites per chain
at a fixed width of $W=2$ chains per layer. The MTP reproduces the main features of the DFT energy profiles over the range of chain lengths examined [Fig.~\ref{sm:paths}].

\begin{figure}[!ht]
\centering
\includegraphics[width=0.84\linewidth]{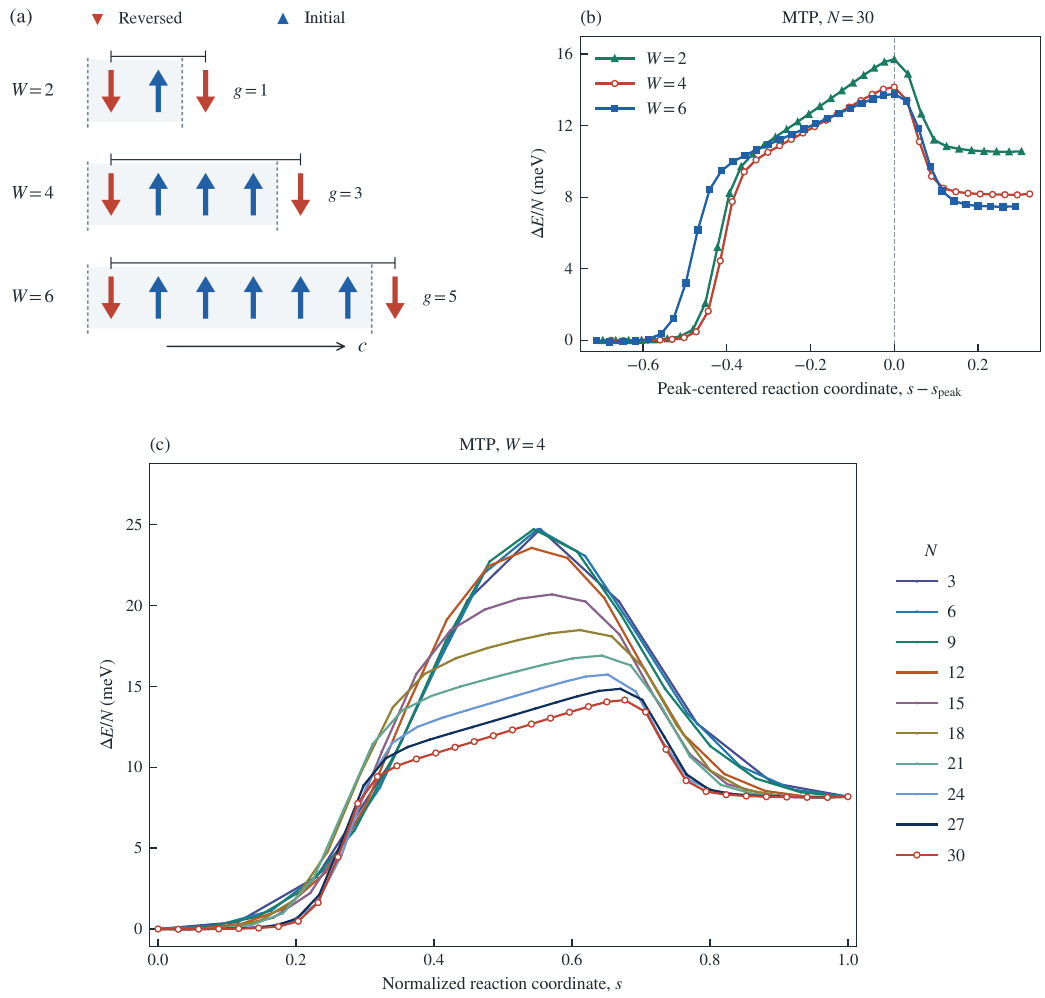}
\caption{Finite-size effects on single-chain reversal. (a) Schematic illustrations of chain arrangements for different $W$. (b) Energy profiles for different $W$ at $N=30$. (c) Energy profiles for different $N$ at $W=4$. $\Delta E$ is the average energy change per layer relative to the initial state, and $N$ is the number of Nb--O units per chain.
Here, $g=W-1$ denotes the number of unreversed chains separating a reversed chain from its periodic image, and $s_{\mathrm{peak}}$ is the reaction
coordinate at the maximum energy of each pathway.}\label{sm:size}
\end{figure}

\clearpage
\smsub{4.4}{Finite-size effects on single-chain reversal}
To investigate finite-size effects on single-chain reversal, we performed MTP-based CI-NEB calculations using periodic supercells with different numbers of chains per layer ($W$) and numbers of Nb sites per chain ($N$). At $N=30$, the peak value of $\Delta E/N$ decreases with increasing $W$.
The values for $W=4$ and $W=6$ differ by only 2.8\% [Fig.~\ref{sm:size}(b)].
We therefore used $W=4$ to examine the dependence on chain length.

As shown in Fig.~\ref{sm:size}(c), the barrier per Nb--O unit, $\Delta E^\ddagger/N$, remains nearly constant for $N\leq9$ and decreases for $N>9$.
This behavior is consistent with a crossover from nearly concerted reversal of short chains to local nucleation followed by segment growth in longer chains.

\clearpage
\begin{figure}[!ht]
\centering
\includegraphics[width=0.84\linewidth]{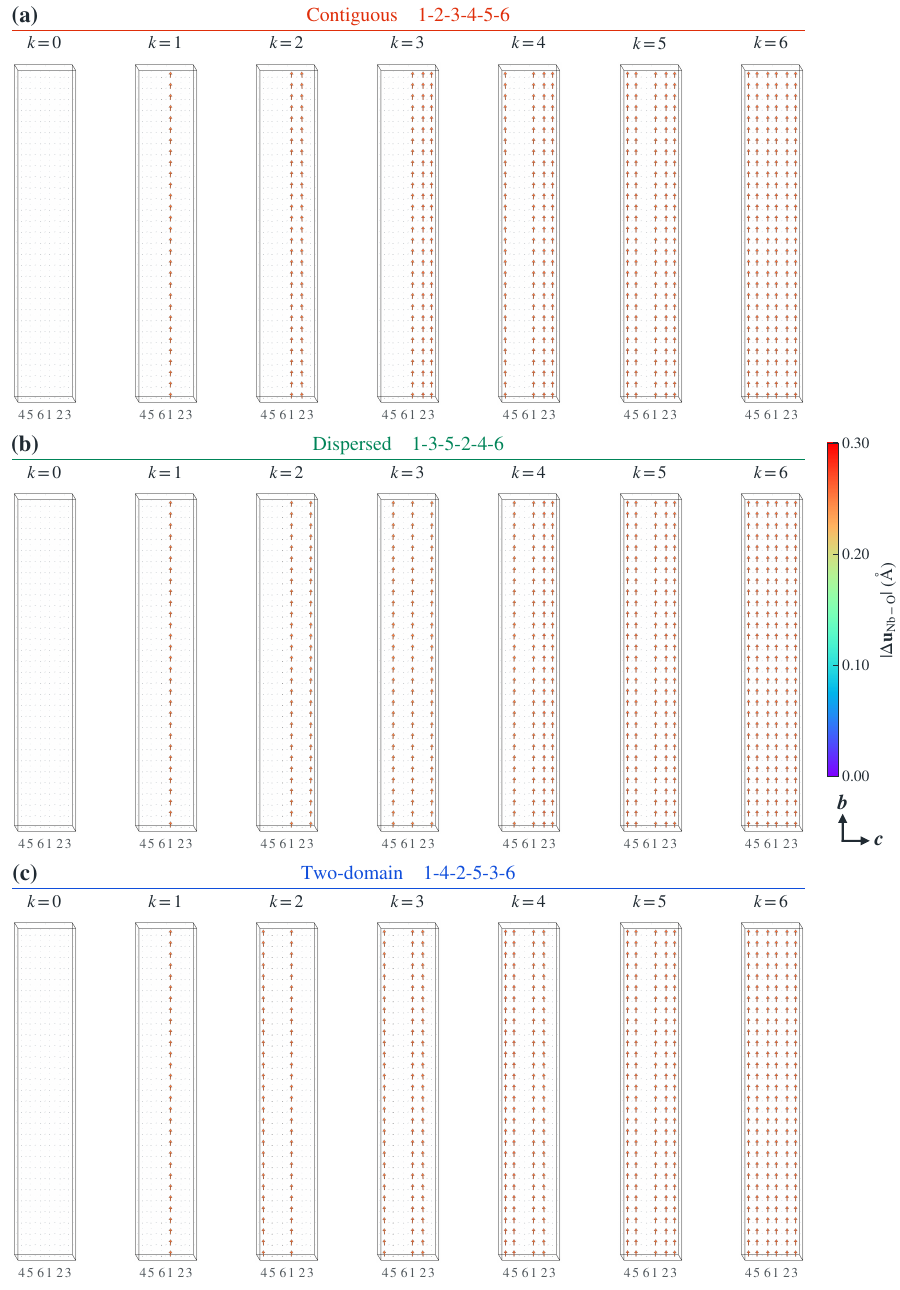}
\caption{Complete sequence of zero-field configurations for (a) contiguous growth, (b) dispersed reversal, and (c) two-domain growth.
The headings give the reversal sequence, and $k$ denotes the number of fully reversed chains.
The numbers below each cell identify the chains along $c$.
Arrows show the change in Nb off-centering relative to the initial configuration ($k=0$), and color indicates its magnitude.
The configurations at $k=2$, 3, and 4 are compared in Fig.~\ref*{fig:3}(d) of the main text.}\label{sm:sequences}
\end{figure}

\clearpage
\smsec{5}{Structural relaxation under a cyclic electric field}

We performed the structural relaxations in Fig.~\ref*{fig:4}(a) of the main text using self-consistent finite-field DFT~\cite{Souza_2002_PRL,PhysRevLett.89.157602,LIU2027115271} with a $\Gamma$-centered $3\times9\times6$ $k$-point mesh.
At each field step, the ionic positions were relaxed until the maximum residual force fell below 0.03~eV/\AA{}, with the lattice vectors of the 16-atom conventional cell held fixed.
This procedure describes quasistatic homogeneous switching within the conventional cell.

Starting from the zero-field state A, we swept the electric field along the $b$ axis through $0\to+40\to-40\to0$~\mv.
We sampled the cycle at 2~\mv{} intervals. The relaxed structure at each step served as the starting configuration for the next.
We denote the zero-field states obtained after the positive and negative field sweeps by B and \stateAprime, respectively.

At field step $n$, we averaged the local order parameter defined in Eq.~(\ref*{eq:local-order}) of the main text over the four Nb sites:
\begin{equation}
 \bar{s}(n)=\frac{1}{4}\sum_{i=1}^{4}s_i(n).
 \label{sm:cycle}
\end{equation}
We used state A as the reference for $s_i(n)$ and retained the same O neighbors and periodic images throughout the cycle.

\smsec{6}{Zero-field shift-current response}

\begin{figure}[!ht]
\centering
\includegraphics[width=0.5\linewidth]{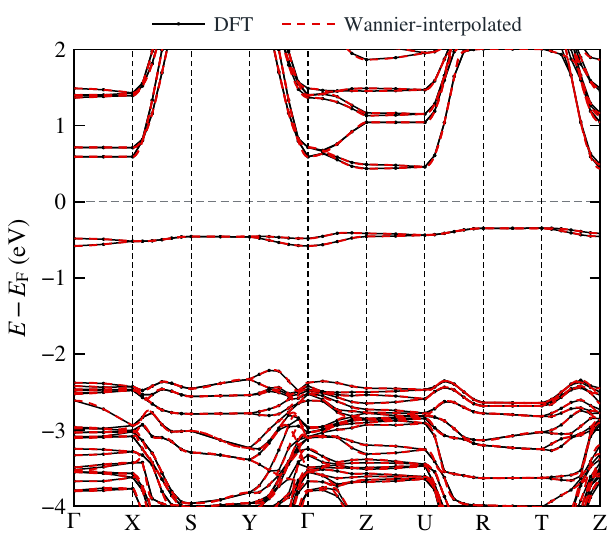}
\caption{DFT bands (black line) superposed with Wannier interpolated bands (red dashed line) of $\mathrm{C}2$-NbOCl$_2$.}\label{sm:bands}
\end{figure}

We calculated the shift-current spectra~\cite{Sipe_2000_PRB,Young_2012_PRL} of the three zero-field structures A, B, and \stateAprime{} by Wannier interpolation.
For each structure, we first computed 96 bands on a $\Gamma$-centered $4\times12\times8$ $k$-point mesh without spin--orbit coupling.
Starting from projections onto Nb $d$, O $p$, and Cl $p$ orbitals, we constructed 56 maximally localized Wannier functions with Wannier90~\cite{Mostofi_2014_CPC}.
The outer and frozen energy windows were $[-8.0,12.4]$ and $[-8.0,6.8]$~eV, respectively.
Figure~\ref{sm:bands} shows good agreement between the Wannier interpolated bands and DFT bands.
We then used \texttt{postw90} to evaluate the shift-current conductivity by Wannier interpolation~\cite{IbanezAzpiroz_2018_PRB}
on a denser $9\times27\times18$ mesh for photon energies from 0 to 3~eV in steps of 0.02~eV.
The Gaussian broadening was 0.10~eV and the intermediate-state broadening was 0.04~eV.

For light polarized along $c$, the shift-current conductivity along $b$ was obtained by projecting the Cartesian response tensor onto the crystallographic axes:
\begin{equation}
\sigma^{bcc}(\omega)=2\left[c_x^2\sigma_{\mathrm{single}}^{yxx}(\omega)
 +2c_xc_z\sigma_{\mathrm{single}}^{yxz}(\omega)
 +c_z^2\sigma_{\mathrm{single}}^{yzz}(\omega)\right].
\label{sm:shift}
\end{equation}
Here $\hat{\mathbf b}=(0,1,0)$ and $\hat{\mathbf c}=(c_x,0,c_z)$ are unit vectors along the crystallographic $b$ and $c$ axes, respectively.
Here, $\sigma_{\mathrm{single}}^{y\alpha\beta}$ denotes the response of one spin channel.
The prefactor of two accounts for spin degeneracy in the absence of spin--orbit coupling.

\clearpage
\section*{References}
\bibliography{Reference}